\documentclass[11pt,a4paper]{article}
\usepackage[T1]{fontenc}
\usepackage[utf8]{inputenc}
\usepackage{lmodern}
\usepackage[margin=2.5cm]{geometry}
\usepackage{microtype}
\usepackage{amsmath,amssymb}
\usepackage{amsthm}
\usepackage{graphicx}
\usepackage{booktabs}
\usepackage{algorithm}
\usepackage{algpseudocode}
\usepackage{tikz}
\usetikzlibrary{arrows.meta,positioning,calc}
\usepackage[numbers,sort&compress]{natbib}
\usepackage{authblk}
\usepackage[colorlinks=true,linkcolor=blue,citecolor=blue,urlcolor=blue]{hyperref}

\graphicspath{{./}{figures/}}

\theoremstyle{plain}
\newtheorem{theorem}{Theorem}
\newtheorem{proposition}[theorem]{Proposition}
\newtheorem{lemma}[theorem]{Lemma}

\newtheorem{conjecture}[theorem]{Conjecture}
\theoremstyle{definition}

\theoremstyle{remark}
\newtheorem{remark}{Remark}

\newcommand{\R}{\mathbb{R}}
\newcommand{\C}{\mathbb{C}}
\newcommand{\N}{\mathbb{N}}
\newcommand{\Q}{\mathbb{Q}}
\newcommand{\Z}{\mathbb{Z}}
\newcommand{\ket}[1]{|#1\rangle}
\newcommand{\bra}[1]{\langle #1|}
\newcommand{\braket}[2]{\langle #1|#2\rangle}
\newcommand{\Tr}{\operatorname{Tr}}
\newcommand{\diag}{\operatorname{diag}}
\newcommand{\Var}{\operatorname{Var}}
\newcommand{\re}{\operatorname{Re}}

\newcommand{\tH}{t_{\mathrm{H}}}

\title{Continuous-time Riemann Quantum Walk}
\author[1]{J. L. E. da Silva\thanks{\href{mailto:leonardo.esteves@ufc.br}{leonardo.esteves@ufc.br}}}
\author[2]{D. L. Ferreira\thanks{\href{mailto:diego.ferreira@inter.co}{diego.ferreira@inter.co}}}
\affil[1]{Federal University of Cear\'a, Itapaj\'e Campus, Itapaj\'e, Cear\'a, Brazil}
\affil[2]{Inter Science, Belo Horizonte, Minas Gerais, Brazil}
\date{\today}

\begin{document}

\maketitle

\begin{abstract}
We construct, for every $n\ge 1$, a continuous-time quantum walk on a weighted path graph with $n$ vertices whose Hamiltonian $J_n$ is a Jacobi matrix with spectrum \emph{exactly} $\{\gamma_1,\dots,\gamma_n\}$, the ordinates of the first $n$ non-trivial zeros $\tfrac12+i\gamma_k$ of $\zeta(s)$. The walk operator is $U_n(t)=e^{-itJ_n}=V_ne^{-it\Gamma_n}V_n^{\top}$ with $\Gamma_n=\diag(\gamma_1,\dots,\gamma_n)$. The couplings follow from the three-term recurrence of the polynomials orthogonal with respect to the uniform measure on the zeros. The characteristic polynomial of $J_n$ is $\prod_k(x-\gamma_k)$, and the power sums of the zeros are weighted Motzkin paths on the graph. We prove existence and uniqueness, a no-go theorem forbidding any nested (truncation) realization, the asymptotics of the couplings ($a_1^{(n)}/\gamma_n\to\tfrac12$, $b_j^{(n)}/\gamma_n\to j/(2\sqrt{4j^2-1})$), a Lambert-$W$ law $\tH(n)=2\pi n/\gamma_n=W(n/e)+o(1)$ for the Heisenberg time, time-averaged uniform mixing, and an obstruction to perfect state transfer for $n\ge3$ under the linear-independence conjecture. The walk is the Krylov chain of the zeros. Its spread complexity has an exact plateau at $(n-1)/2$ and, unlike a Poisson spectrum of the same density, an $n$-independent peak at $\approx0.64(n-1)$. Assuming the Riemann Hypothesis (RH), the return amplitude obeys $\tH\,\re A_n(\log x)\to-\Lambda(x)/\sqrt{x}$, so the walk resonates exactly at prime powers. Its Montgomery-smoothed return probability is the pair-correlation form factor, and the determinant of a chiral version converges to $\Xi(z)/\Xi(0)$.
\end{abstract}


\section{Introduction}\label{sec:intro}

The non-trivial zeros $\rho=\beta+i\gamma$ of the Riemann zeta function $\zeta(s)$ are the most studied spectrum in mathematics that is not (yet) known to be the spectrum of anything. The Hilbert--P\'olya idea, that the ordinates $\gamma$ might be the eigenvalues of a self-adjoint operator, has motivated a long line of work at the interface between number theory and physics~\cite{BerryKeating1999,SchumayerHutchinson2011,BenderBrodyMuller2017}. Montgomery's pair-correlation theorem~\cite{Montgomery1973} and Odlyzko's computations~\cite{Odlyzko1987} showed that, locally, the zeros are distributed like the eigenvalues of large random Hermitian matrices of the Gaussian unitary ensemble (GUE)~\cite{Mehta2004}, which is the statistical signature of quantum chaos~\cite{BGS1984,Berry1985}.

Quantum walks are the natural language for asking what a spectrum \emph{does} when it drives coherent dynamics. Continuous-time quantum walks (CTQWs) were introduced by Farhi and Gutmann~\cite{FarhiGutmann1998}; they are universal for quantum computation~\cite{Childs2009} and model coherent transport on networks~\cite{MulkenBlumen2011,Kempe2003,VenegasAndraca2012}. Konno developed much of the mathematics of the subject. He obtained weak limit theorems for the one-dimensional discrete-time walk~\cite{Konno2002QIP}, together with the new type of limit theorems in~\cite{Konno2005JMSJ}, the limit theorem for the continuous-time walk on the line~\cite{Konno2005PRE}, and the monograph~\cite{Konno2008LNM}. Most relevant here, Konno and Sato~\cite{KonnoSato2012} related the spectrum of the Grover walk on a finite graph to the Ihara and Sato zeta functions of the graph. This was later developed into the \emph{Grover/Zeta correspondence}~\cite{KomatsuKonnoSato2021} and into absolute zeta functions~\cite{Konno2023absolute}. In that work the zeta function is \emph{produced by} the walk: it is a graph zeta function determined by the graph.

A complementary work starts from the arithmetic object and asks for a quantum device that \emph{encodes} it. Ramos and Mendes~\cite{RamosMendes2014} proposed the \emph{Riemannian quantum circuit}. Its $2^N\times2^N$ unitary has eigenvalues tied to the first $k=2^N$ zeros on the critical line through a Cayley transform, $U_R=(I-iB/a)(I+iB/a)^{-1}$ with $a=\tfrac12$, so that the eigenphases are $\theta_j=-\pi+\arctan[-b_j/(\tfrac14-b_j^2)]\approx-\pi+1/b_j$. They gave a gate decomposition and analysed the multipartite entanglement of the resulting \emph{Riemannian state}. Related works use quantum registers to compute prime-number functions~\cite{LatorreSierra2014}, or locate the lowest zeros experimentally with Floquet-engineered qubits~\cite{He2020PRA,He2021npj}.

The linear algebra behind our construction is classical, and we say so at the outset. Reconstructing a Jacobi matrix from its eigenvalues and the first components of its eigenvectors is the inverse spectral problem solved by Hochstadt, de~Boor--Golub and Gragg--Harrod~\cite{Hochstadt1974,deBoorGolub1978,GraggHarrod1984}. It is also the standard tool for engineering XX spin chains with a prescribed spectrum, for instance chains with perfect state transfer~\cite{VinetZhedanov2012,Kay2010,Christandl2004}. The same tridiagonal matrix is the Hamiltonian of the \emph{Krylov chain} generated by the Lanczos recursion~\cite{ViswanathMuller1994,Parker2019,Balasubramanian2022,Rabinovici2025}, whose hopping amplitudes define Krylov and spread complexity. Hamiltonian realisations of the zeros themselves have a long history, from the $xp$ model and its regularisations~\cite{BerryKeating1999,Sierra2019} to non-Hermitian~\cite{BenderBrodyMuller2017} and relativistic~\cite{Tamburini2025} proposals. While this work was being completed, a preprint by Ebrahem~\cite{Ebrahem2026} studied the ``spectral coherence'' $|N^{-1}\sum_ke^{i\gamma_ku}|^2$ of the zeros, which is the survival probability of a uniform superposition of states with energies $\gamma_k$. Using Landau's formula, it established statistical detection laws for the echoes of this coherence at prime powers. That work uses the diagonal operator $\diag(\gamma_k)$ only as a formal device: it constructs no Hamiltonian, quantum walk or spin chain.

Our contribution is to take the classical construction seriously for the zeta zeros and to work out what it implies for quantum dynamics. The construction itself is not the novelty. We build a \emph{quantum walk}, not a circuit, whose Hamiltonian has the zeros \emph{exactly and linearly} as its spectrum: a nearest-neighbour hopping operator on a path, with couplings obtained \emph{combinatorially} from orthogonal polynomials. Relative to the works above, the new results are the following.
\begin{enumerate}
\item \emph{Exact, linear and local encoding.} The evolution operator is $U_n(t)=V_ne^{-it\Gamma_n}V_n^\top$ with $\Gamma_n=\diag(\gamma_1,\dots,\gamma_n)$ \emph{exactly}, for every $n$ (not only $n=2^N$), and it is generated by a \emph{local} Hamiltonian. In~\cite{RamosMendes2014} the phases $\theta_j\approx1/b_j$ compress the zeros non-linearly. In~\cite{Ebrahem2026} the generator is the non-local operator $\diag(\gamma_k)$ acting on an abstract register. Continuous time $t$ is the variable conjugate to the zeros, and through the explicit formula it is conjugate to $\log x$.
\item \emph{Combinatorics and rigidity of the chain.} The couplings are the recurrence coefficients of the polynomials orthogonal on the zeros, and the power sums of the zeros count weighted Motzkin paths (Theorem~\ref{thm:motzkin}). Unlike the graph-to-zeta direction of Konno--Sato~\cite{KonnoSato2012,KomatsuKonnoSato2021}, here $\zeta$ determines the graph, and the graph cannot be grown by adding vertices (Proposition~\ref{prop:nogo}).
\item \emph{Growth laws.} We prove how the couplings, the bandwidth and the Heisenberg time scale with $n$. The root couplings converge to those of the shifted Legendre polynomials, with explicit $1/\tau_n$ corrections, and the Heisenberg time is $W(n/e)$ (Section~\ref{sec:growth}).
\item \emph{Krylov complexity of the zeros.} The Riemann walk \emph{is} the Krylov chain of the zeros (Proposition~\ref{prop:krylov}). Its spread complexity has an exact plateau at $(n-1)/2$ and shows a peak at $\approx0.64(n-1)$ near $t\approx\frac12\tH$. The peak is absent for a Poisson spectrum of the same density, which makes it a transport signature of the rigidity of the zeros (Section~\ref{sec:krylov}).
\item \emph{Arithmetic read-out with a physical Hamiltonian.} Assuming RH, the return amplitude at $t=\log x$, rescaled by the Heisenberg time $\tH=W(n/e)+o(1)$, converges to $-\Lambda(x)/\sqrt x$, with an explicit error term (Theorem~\ref{thm:landau}). The time-smoothed return probability \emph{is} Montgomery's pair-correlation function (Theorem~\ref{thm:montgomery}). A chiral version of the walk reconstructs Riemann's $\Xi$ function as a determinant, and its Green function reconstructs $\Xi'/2\Xi$ (Theorem~\ref{thm:xi}).
\item \emph{A quantum-information face of an arithmetic conjecture.} Perfect state transfer or exact revival in a Riemann walk with $n\ge3$ would produce a rational relation among $\gamma_1,\gamma_2,\gamma_3$, contradicting the linear-independence conjecture (LI)~\cite{RubinsteinSarnak1994} (Theorem~\ref{thm:pst}).
\end{enumerate}

Every result is proved in full, apart from classical theorems that we quote with references: the Riemann--von Mangoldt formula, Landau's formula, Montgomery's theorem, Hadamard's factorisation theorem, Dirichlet's approximation theorem and the Mandelstam--Tamm bound. We also note that this work does not rely on the recent unconditional result that more than two thirds of the zeros are simple and lie on the critical line~\cite{alpoge2026more}.
Section~\ref{sec:prelim} collects the background. Section~\ref{sec:construction} contains the combinatorial construction. Section~\ref{sec:growth} studies how the walk changes as the subset of zeros grows. Section~\ref{sec:dynamics} treats the quantum dynamics and the Krylov (spread) complexity of the walk, Section~\ref{sec:arith} the arithmetic information carried by the walk, and Section~\ref{sec:chiral} the chiral walk and the $\Xi$ function. Section~\ref{sec:impl} discusses implementation, and Section~\ref{sec:concl} concludes.

\section{Preliminaries}\label{sec:prelim}

\subsection{Zeros of the zeta function}
Write the non-trivial zeros as $\rho=\beta+i\gamma$ and order the positive ordinates (with multiplicity) as $0<\gamma_1\le\gamma_2\le\cdots$. 
Let $N(T)=\#\{\rho:0<\gamma\le T\}$, we use the following classical facts~\cite{Titchmarsh1986,Edwards1974}, starting with, the Riemann--von Mangoldt relation:
\[
N(T)=\frac{T}{2\pi}\log\frac{T}{2\pi e}+\frac78+S(T)+O(T^{-1}),
\]
where $S(T)=O(\log T)$. In particular $N(T)=\frac{T}{2\pi}\log\frac{T}{2\pi e}+O(\log T)$.

All zeros with $0<\gamma\le 3\cdot10^{12}$ are simple and lie on the critical line~\cite{PlattTrudgian2021}. Turing's method matches the number of sign changes of Hardy's $Z$-function with $N(T)$, and this match certifies both properties. Hence $\gamma_1<\gamma_2<\cdots<\gamma_n$ are distinct and $\rho_k=\frac12+i\gamma_k$ for every $n$ of practical interest (more than $10^{13}$ zeros).
The walk needs distinct ordinates. For the asymptotic statements ($n\to\infty$) we therefore assume in addition that all zeros are simple, as is universally conjectured. For every $n$ in the verified range, then $N(\gamma_n)=n$.

For fixed $x>1$, as $T\to\infty$~\cite{Landau1911,Gonek1993},
\begin{equation}\label{eq:landau}
\sum_{0<\gamma\le T}x^{\rho}=-\frac{T}{2\pi}\Lambda(x)+O_x(\log T),
\end{equation}
where $\Lambda$ is the von Mangoldt function ($\Lambda(p^k)=\log p$ and $\Lambda(x)=0$ otherwise, including non-integers). Let $w(u)=4/(4+u^2)$ and consider the Montgomery relation~\cite{Montgomery1973}:
\begin{equation}\label{eq:montF}
F(\alpha;T)=\frac{2\pi}{T\log T}\sum_{0<\gamma,\gamma'\le T}T^{i\alpha(\gamma-\gamma')}w(\gamma-\gamma').
\end{equation}
Assuming RH, $F(\alpha;T)=(1+o(1))T^{-2\alpha}\log T+\alpha+o(1)$ uniformly for $0\le\alpha\le1$. Montgomery conjectured $F(\alpha;T)\to1$ for $\alpha\ge1$, which is equivalent to the GUE pair-correlation law $1-(\sin\pi u/\pi u)^2$. It is conjectured (linear-independence conjecture, LI) that the positive ordinates $\gamma_1,\gamma_2,\ldots$ are linearly independent over $\Q$~\cite{RubinsteinSarnak1994}; this is open.

We also use Riemann's function $\xi(s)=\frac12s(s-1)\pi^{-s/2}\Gamma(s/2)\zeta(s)$ and $\Xi(z)=\xi(\frac12+iz)$. The function $\Xi$ is even, entire, of order one, real on $\R$, and its zeros are the numbers $\pm(\rho-\frac12)/i$; under RH these are exactly $\pm\gamma_k$.

\subsection{Continuous-time quantum walks and Jacobi matrices}
A CTQW on a weighted graph with $n$ vertices and Hermitian weighted adjacency matrix $H$ evolves as $\ket{\psi(t)}=e^{-iHt}\ket{\psi(0)}$ on $\C^n=\mathrm{span}\{\ket1,\ldots,\ket n\}$~\cite{FarhiGutmann1998,MulkenBlumen2011}. A \emph{Jacobi matrix} is a real symmetric tridiagonal matrix
\begin{equation}\label{eq:jacobi}
J=\begin{pmatrix}
a_1 & b_1 & & & \\
b_1 & a_2 & b_2 & & \\
 & \ddots & \ddots & \ddots & \\
 & & b_{n-2} & a_{n-1} & b_{n-1}\\
 & & & b_{n-1} & a_n
\end{pmatrix},\qquad b_j>0 .
\end{equation}
It is the weighted adjacency matrix of the path $1-2-\cdots-n$ with edge weights $b_j$ and on-site potentials (self-loops) $a_j$. We write $J^{[j]}$ for its leading $j\times j$ principal submatrix and $P_j(x)=\det(xI_j-J^{[j]})$, with $P_0\equiv1$.

\section{Combinatorial construction of the Riemann walk}\label{sec:construction}

\subsection{Orthogonal polynomials on the zeros}
Fix $n\ge1$ and distinct reals $x_1<\cdots<x_n$ with weights $w_k>0$, $\sum_kw_k=1$, and let $\mu=\sum_kw_k\delta_{x_k}$. For the Riemann walk we take $x_k=\gamma_k$ and $w_k=1/n$, i.e.
\begin{equation}\label{eq:mu}
\mu_n=\frac1n\sum_{k=1}^n\delta_{\gamma_k},
\end{equation}
the normalised counting measure of the first $n$ zeros. The choice $w_k=1/n$ is canonical: it is the only choice that makes the initial vertex an \emph{equal} superposition of all energy eigenstates.

\begin{proposition}
\label{thm:main}
Let $\mu=\sum_{k=1}^nw_k\delta_{x_k}$ be as above.
\begin{enumerate}
\item[(i)] Gram--Schmidt orthonormalisation of $1,x,\ldots,x^{n-1}$ in $L^2(\mu)$ yields polynomials $p_0,\ldots,p_{n-1}$ with $\deg p_j=j$, positive leading coefficients $\kappa_j$, and $\int p_ip_j\,d\mu=\delta_{ij}$.
\item[(ii)] There are unique $a_1,\ldots,a_n\in\R$ and $b_1,\ldots,b_{n-1}>0$ such that, for $0\le j\le n-1$ and every node $x=x_k$,
\begin{equation}\label{eq:ttr}
x\,p_j(x)=b_{j+1}p_{j+1}(x)+a_{j+1}p_j(x)+b_jp_{j-1}(x),
\end{equation}
with the conventions $b_0p_{-1}\equiv0$ and $b_np_n\equiv0$. Explicitly, $a_{j+1}=\int x\,p_j^2\,d\mu$ and $b_{j+1}=\kappa_j/\kappa_{j+1}$.
\item[(iii)] The matrix $V\in\R^{n\times n}$, $V_{jk}=\sqrt{w_k}\,p_{j-1}(x_k)$, is orthogonal, and the Jacobi matrix $J$ built from (ii) satisfies
\begin{equation}\label{eq:spectral}
J=V\diag(x_1,\ldots,x_n)V^{\top},\qquad V_{1k}=\sqrt{w_k}.
\end{equation}
\item[(iv)] If $J'$ is any $n\times n$ Jacobi matrix with spectrum $\{x_k\}$ whose normalised eigenvectors $v'_k$ satisfy $(v'_k)_1^2=w_k$, then $J'=J$.
\end{enumerate}
In particular, for $\mu=\mu_n$ in~\eqref{eq:mu} there is a unique Jacobi matrix $J_n$, the \emph{Riemann walk Hamiltonian}, such that
\begin{equation}\label{eq:U}
U_n(t)=e^{-itJ_n}=V_n\,e^{-it\Gamma_n}\,V_n^{\top},\qquad \Gamma_n=\diag(\gamma_1,\ldots,\gamma_n),\qquad |(V_n)_{1k}|^2=\frac1n .
\end{equation}
\end{proposition}

\begin{proof}
(i) The evaluation map $E:\mathcal P_{n-1}\to\C^n$, $f\mapsto(f(x_1),\ldots,f(x_n))$, on polynomials of degree $\le n-1$ is an isomorphism, since its matrix is a Vandermonde matrix with distinct nodes. Hence $\langle f,g\rangle=\int fg\,d\mu=\sum_kw_kf(x_k)g(x_k)$ is an inner product on $\mathcal P_{n-1}$ and $L^2(\mu)\cong\mathcal P_{n-1}$. Gram--Schmidt applied to the basis $1,\ldots,x^{n-1}$ gives the $p_j$ with the stated properties, and they are unique once the leading coefficients are required to be positive.

(ii) For $j\le n-2$, $xp_j\in\mathcal P_{n-1}$, so $xp_j=\sum_{i\le j+1}c_ip_i$ with $c_i=\langle xp_j,p_i\rangle=\langle p_j,xp_i\rangle$. For $i+1<j$ we have $xp_i\in\mathcal P_{j-1}\perp p_j$, so $c_i=0$. Comparing leading coefficients gives $c_{j+1}=\kappa_j/\kappa_{j+1}=:b_{j+1}>0$. Next, $c_j=\langle xp_j,p_j\rangle=:a_{j+1}$, and $c_{j-1}=\langle p_j,xp_{j-1}\rangle=b_j$ by the previous step applied to $j-1$. For $j=n-1$, the function $r=xp_{n-1}-a_np_{n-1}-b_{n-1}p_{n-2}$ is orthogonal in $L^2(\mu)$ to $p_0,\ldots,p_{n-1}$, by the same computation. These span $L^2(\mu)$, so $r=0$ in $L^2(\mu)$, i.e.\ $r(x_k)=0$ for all $k$. This is~\eqref{eq:ttr} with $b_np_n\equiv0$ on the nodes. Uniqueness of the coefficients follows from the linear independence of the $p_j$.

(iii) Orthonormality $\sum_kw_kp_i(x_k)p_j(x_k)=\delta_{ij}$ means $VV^\top=I$, so $V$ is orthogonal. Evaluating~\eqref{eq:ttr} at $x=x_k$ and multiplying by $\sqrt{w_k}$ gives $(JV)_{jk}=x_kV_{jk}$, i.e.\ $JV=V\diag(x)$. Finally $p_0=1$ because $\mu$ is a probability measure, so $V_{1k}=\sqrt{w_k}$.

(iv) Write $J'$ with entries $a'_j,b'_j$ and orient the eigenvectors so that $(v'_k)_1=\sqrt{w_k}>0$. Since $b'_j\ne0$, the relation $J'e_j=b'_{j-1}e_{j-1}+a'_je_j+b'_je_{j+1}$ shows inductively that $e_{j+1}=q_j(J')e_1$, where $q_j$ is a real polynomial of degree $j$ with positive leading coefficient $(b'_1\cdots b'_j)^{-1}$. Then

\[
\delta_{ij}=\langle e_{i+1},e_{j+1}\rangle=\langle q_i(J')e_1,q_j(J')e_1\rangle=\sum_k(v'_k)_1^2\,q_i(x_k)q_j(x_k)=\int q_iq_j\,d\mu ,
\]

so the $q_j$ are orthonormal in $L^2(\mu)$ with positive leading coefficients. By (i), $q_j=p_j$. Hence $a'_{j+1}=\langle J'e_{j+1},e_{j+1}\rangle=\int xq_j^2d\mu=a_{j+1}$ and $b'_{j+1}=\langle J'e_{j+1},e_{j+2}\rangle=\int xq_jq_{j+1}d\mu=b_{j+1}$.

The final statement follows by applying (i)--(iii) to $\mu_n$, which is legitimate because $\gamma_1<\cdots<\gamma_n$ are distinct. Then $e^{-itJ_n}=Ve^{-it\Gamma_n}V^\top$ follows from~\eqref{eq:spectral} and the spectral theorem.
\end{proof}

\begin{remark}
Proposition~\ref{thm:main} is the classical inverse spectral problem for Jacobi matrices~\cite{Hochstadt1974,deBoorGolub1978,GraggHarrod1984}, specialised to zeta zeros. The point here is not the existence of \emph{some} Hermitian matrix with these eigenvalues; $\Gamma_n$ itself is one. The point is the existence of a \emph{unique local} one, a nearest-neighbour walk on a line, whose structure is determined by the arithmetic of the zeros through the orthogonal polynomials of $\mu_n$.
\end{remark}

\begin{proposition}
\label{prop:charpoly}
Let $J$ be the Jacobi matrix of Proposition~\ref{thm:main}. Then:
\begin{enumerate}
\item[(i)] $P_{j}(x)=(x-a_j)P_{j-1}(x)-b_{j-1}^2P_{j-2}(x)$ for $j\ge2$, with $P_0=1$ and $P_1=x-a_1$. Moreover $p_j=P_j/(b_1\cdots b_j)$ for $0\le j\le n-1$, and $P_n(x)=\prod_{k=1}^n(x-x_k)$. For the Riemann walk,
\begin{equation}\label{eq:charpoly}
\det(xI-J_n)=\prod_{k=1}^n(x-\gamma_k)=:\mathcal R_n(x).
\end{equation}
\item[(ii)] The normalised eigenvector of $J$ for the eigenvalue $x_k$ is
\[v_k=\sqrt{w_k}\,(p_0(x_k),\ldots,p_{n-1}(x_k))^\top,\]
and
\begin{equation}\label{eq:christoffel}
\sum_{j=0}^{n-1}p_j(x_k)^2=\frac1{w_k}\quad(=n\ \text{for the Riemann walk}).
\end{equation}
\item[(iii)] For every $k$,
\begin{equation}\label{eq:CD}
P_{n-1}(x_k)\,\mathcal R_n'(x_k)=\frac{b_1^2\cdots b_{n-1}^2}{w_k}.
\end{equation}
In particular $\operatorname{sign}P_{n-1}(x_k)=(-1)^{n-k}$, so the zeros of $P_{n-1}$ strictly interlace $x_1<\cdots<x_n$. For the Riemann walk, $P_{n-1}(\gamma_k)\prod_{l\neq k}(\gamma_k-\gamma_l)=n\,b_1^2\cdots b_{n-1}^2$.
\end{enumerate}
\end{proposition}

\begin{proof}
(i) Expanding $\det(xI_j-J^{[j]})$ along its last row gives the recurrence. The polynomials $\tilde p_j:=P_j/(b_1\cdots b_j)$ satisfy~\eqref{eq:ttr} with the same initial data $\tilde p_0=1$ and $\tilde p_1=(x-a_1)/b_1=p_1$ (from~\eqref{eq:ttr} with $j=0$). Hence $\tilde p_j=p_j$. $P_n$ is the characteristic polynomial of $J$, which by~\eqref{eq:spectral} has the simple roots $x_k$.
(ii) This is column $k$ of~\eqref{eq:spectral}; the identity~\eqref{eq:christoffel} is the normalisation $\sum_jV_{jk}^2=1$ of that column.
(iii) Multiply~\eqref{eq:ttr}, written for $P$'s, at the point $x$ by $P_j(y)$, subtract the same expression with $x\leftrightarrow y$, and sum for $j=0,\ldots,n-1$. The sum telescopes to the Christoffel--Darboux identity
\[
(x-y)\sum_{j=0}^{n-1}\frac{P_j(x)P_j(y)}{b_1^2\cdots b_j^2}=\frac{P_n(x)P_{n-1}(y)-P_{n-1}(x)P_n(y)}{b_1^2\cdots b_{n-1}^2}.
\]
Divide by $x-y$, let $y\to x$, and evaluate at $x=x_k$, where $P_n(x_k)=0$. This gives $\sum_jp_j(x_k)^2=P_n'(x_k)P_{n-1}(x_k)/(b_1^2\cdots b_{n-1}^2)$, and~\eqref{eq:CD} follows from~\eqref{eq:christoffel}. Since $\operatorname{sign}P_n'(x_k)=(-1)^{n-k}$ and the right-hand side of~\eqref{eq:CD} is positive, $P_{n-1}$ alternates in sign on consecutive $x_k$. It therefore has a root in each of the $n-1$ gaps, which accounts for all of its roots.
\end{proof}

\subsection{Combinatorics of the Riemann Walk}

\begin{figure}[!htbp]
\centering
\resizebox{0.97\textwidth}{!}{%
\begin{tikzpicture}[scale=1.0,
  vtx/.style={circle,draw=black!70,fill=blue!8,minimum size=6.5mm,inner sep=0pt,font=\small},
  lab/.style={font=\scriptsize}]
\node at (-0.9,0.9) {\textbf{(a)}};
\foreach \i/\x in {1/0,2/1.6,3/3.2} {\node[vtx] (v\i) at (\x,0) {$\i$};}
\node (dots) at (4.6,0) {$\cdots$};
\node[vtx] (vn1) at (6.0,0) {\tiny $n\!-\!1$};
\node[vtx] (vn) at (7.6,0) {$n$};
\draw[thick] (v1) -- node[above,lab]{$b_1$} (v2);
\draw[thick] (v2) -- node[above,lab]{$b_2$} (v3);
\draw[thick] (v3) -- (dots);
\draw[thick] (dots) -- (vn1);
\draw[thick] (vn1) -- node[above,lab]{$b_{n-1}$} (vn);
\foreach \v/\a in {v1/a_1,v2/a_2,v3/a_3,vn1/a_{n-1},vn/a_n} {
  \draw[thick,-{Stealth[length=1.6mm]}] (\v.south west) .. controls +(-0.35,-0.6) and +(0.35,-0.6) .. node[below,lab]{$\a$} (\v.south east);}
\node[font=\small,align=left] at (11.0,0.0) {$J_n=V_n\Gamma_nV_n^{\top}$\\[1pt] $\Gamma_n=\diag(\gamma_1,\ldots,\gamma_n)$\\[1pt] $|\braket{1}{v_k}|^2=1/n$};
\end{tikzpicture}}\\[3mm]
\resizebox{0.97\textwidth}{!}{%
\begin{tikzpicture}[scale=0.85]
\node at (-1.9,2.6) {\textbf{(b)}};
\draw[step=1,black!15,very thin] (0,0) grid (8,2);
\foreach \y in {0,1,2} {\node[font=\scriptsize,left] at (0,\y) {$h=\y$};}
\draw[very thick,blue!70!black] (0,0)--(1,1)--(2,1)--(3,2)--(4,2)--(5,1)--(6,2)--(7,1)--(8,0);
\foreach \p in {(0,0),(1,1),(2,1),(3,2),(4,2),(5,1),(6,2),(7,1),(8,0)} {\fill[blue!70!black] \p circle (1.6pt);}
\node[font=\scriptsize,above left] at (0.5,0.5) {$b_1$};
\node[font=\scriptsize,above] at (1.5,1) {$a_2$};
\node[font=\scriptsize,above left] at (2.5,1.5) {$b_2$};
\node[font=\scriptsize,above] at (3.5,2) {$a_3$};
\node[font=\scriptsize,below left] at (4.5,1.5) {$b_2$};
\node[font=\scriptsize,above left] at (5.5,1.5) {$b_2$};
\node[font=\scriptsize,above right] at (6.5,1.5) {$b_2$};
\node[font=\scriptsize,above right] at (7.5,0.5) {$b_1$};
\node[font=\small,align=left] at (12.0,1.0) {weight $=a_2a_3\,b_1^2b_2^4$\\ $\displaystyle\frac1n\sum_{k=1}^n\gamma_k^{m}=\!\!\sum_{\text{Motzkin }0\to0}\!\!\text{weight}$};
\end{tikzpicture}}
\caption{(a) The Riemann walk is a continuous-time quantum walk on a path with on-site potentials $a_j$ (loops) and hoppings $b_j$, the recurrence coefficients of the polynomials orthogonal on the first $n$ zeros. (b) A Motzkin path of length $m=8$ and its weight.}
\label{fig:graph}
\end{figure}
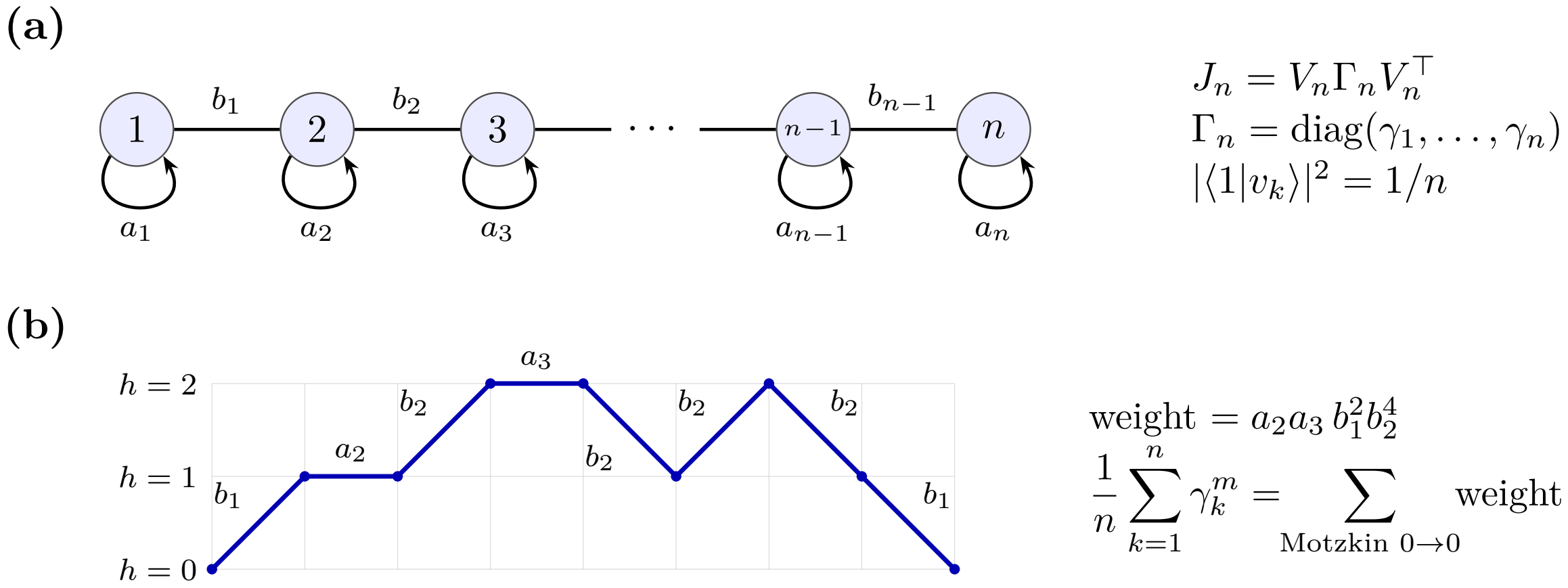

A \emph{Motzkin path} of length $m$ from height $h$ to height $h'$ is a sequence $h=h_0,h_1,\ldots,h_m=h'$ in $\{0,\ldots,n-1\}$ with $|h_{r+1}-h_r|\le1$. Give a level step at height $h$ the weight $a_{h+1}$, and an up step $h\to h+1$ or a down step $h+1\to h$ the weight $b_{h+1}$. The weight of a path is the product of its step weights, described by Fig.~\ref{fig:graph}.

\begin{theorem}
\label{thm:motzkin}
Let $J_n$ be the Riemann walk Hamiltonian and $m\ge0$. Then:
\begin{enumerate}
\item[(i)] $(J_n^m)_{ij}$ is the total weight of the Motzkin paths of length $m$ from height $i-1$ to height $j-1$. In particular
\begin{equation}\label{eq:motzkin}
\frac1n\sum_{k=1}^n\gamma_k^m=(J_n^m)_{11}=\sum_{\substack{\text{Motzkin paths}\\0\to0,\ \text{length }m}}\text{weight},\qquad \sum_{k=1}^n\gamma_k^m=\Tr J_n^m .
\end{equation}
\item[(ii)] For every function $f$ on the spectrum, $\Tr f(J_n)=n\,f(J_n)_{11}$. Equivalently, the total weight of closed Motzkin paths of length $m$ over all starting heights equals $n$ times the weight of those based at height $0$.
\item[(iii)] For $x\notin\{\gamma_k\}$,
\begin{equation}\label{eq:Jfrac}
\frac{\mathcal R_n'(x)}{n\,\mathcal R_n(x)}=\frac1n\sum_{k=1}^n\frac1{x-\gamma_k}=\cfrac{1}{x-a_1-\cfrac{b_1^2}{x-a_2-\cfrac{b_2^2}{\ddots-\cfrac{b_{n-1}^2}{x-a_n}}}} .
\end{equation}
\end{enumerate}
\end{theorem}

\begin{proof}
(i) Expanding the matrix product gives $(J^m)_{ij}=\sum J_{i i_1}J_{i_1i_2}\cdots J_{i_{m-1}j}$. A term is non-zero only if consecutive indices differ by at most one, i.e.\ if $(i-1,i_1-1,\ldots,j-1)$ is a Motzkin path. Each factor is the corresponding step weight: $J_{hh}=a_h$ for a level step at height $h-1$, and $J_{h,h+1}=J_{h+1,h}=b_h$ for a step between heights $h-1$ and $h$. By~\eqref{eq:U}, $(J_n^m)_{11}=\sum_kV_{1k}^2\gamma_k^m=\frac1n\sum_k\gamma_k^m$, and $\Tr J_n^m=\sum_k\gamma_k^m$ because the trace is the sum of the eigenvalues.
(ii) $f(J_n)_{11}=\sum_kV_{1k}^2f(\gamma_k)=\frac1n\sum_kf(\gamma_k)=\frac1n\Tr f(J_n)$.
(iii) The middle expression is $((x-J_n)^{-1})_{11}$ by (ii) with $f(y)=1/(x-y)$. Write $x-J=\begin{pmatrix}x-a_1&-b_1e_1^\top\\-b_1e_1&x-J^{(1)}\end{pmatrix}$, where $J^{(1)}$ is $J$ with its first row and column removed. The Schur-complement formula gives $((x-J)^{-1})_{11}=[x-a_1-b_1^2((x-J^{(1)})^{-1})_{11}]^{-1}$. $J^{(1)}$ is again a Jacobi matrix, with coefficients $(a_2,\ldots;b_2,\ldots)$, and iterating $n-1$ times gives~\eqref{eq:Jfrac}. When $x$ is such that $x-J^{(r)}$ is singular for some $r$, the formula holds by continuity as an identity of rational functions.
\end{proof}

Theorem~\ref{thm:motzkin} is the zeta-zero instance of the Flajolet--Viennot theory~\cite{Flajolet1980,Viennot1983}. It turns analytic quantities attached to the zeros into enumerative ones. The power sums $\sum\gamma_k^m$, and through Newton's identities the coefficients of $\mathcal R_n$, are path counts on the graph of Fig.~\ref{fig:graph}.

\subsection{A no-go theorem for nested realizations}
A natural wish is a single infinite chain whose first $n$ sites carry the first $n$ zeros for every $n$. This is impossible.

\begin{proposition}
\label{prop:nogo}
There is no infinite Jacobi matrix $J_\infty$ (with all $b_j>0$) and no $n\ge1$ such that the leading principal submatrices $J_\infty^{[n]}$ and $J_\infty^{[n+1]}$ have spectra $\{\gamma_1,\ldots,\gamma_n\}$ and $\{\gamma_1,\ldots,\gamma_{n+1}\}$ respectively. Consequently $J_n$ is never the leading $n\times n$ block of $J_{n+1}$; in fact the eigenvalues of the leading $n\times n$ block of $J_{n+1}$ strictly interlace $\gamma_1<\cdots<\gamma_{n+1}$.
\end{proposition}

\begin{proof}
Let $P_j$ be the characteristic polynomials of the leading blocks of $J_\infty$. Suppose both spectral conditions hold. Then $P_n(\gamma_1)=P_{n+1}(\gamma_1)=0$. The recurrence $P_{n+1}(x)=(x-a_{n+1})P_n(x)-b_n^2P_{n-1}(x)$ and $b_n\neq0$ give $P_{n-1}(\gamma_1)=0$. Descending, $P_{n-2}(\gamma_1)=\cdots=P_0(\gamma_1)=0$, which contradicts $P_0\equiv1$. The interlacing statement is Proposition~\ref{prop:charpoly}(iii) applied to $J_{n+1}$.
\end{proof}

Adding one zero therefore reorganises the whole chain, as Fig.~\ref{fig:profiles}(a,b) shows: the Riemann walk is a \emph{global} encoding of the subset $\{\gamma_k\}_{k\le n}$. Section~\ref{sec:growth} shows that, after rescaling by $\gamma_n$, the first couplings nevertheless converge.

\subsection{Algorithm and the case $n=10$}
Proposition~\ref{thm:main} is constructive. The Lanczos process applied to the pair $(\Gamma_n,\,n^{-1/2}\mathbf 1)$ produces the orthonormal Krylov basis $q_j=p_{j-1}(\Gamma_n)n^{-1/2}\mathbf 1$ together with $a_j,b_j$ (Algorithm~\ref{alg:lanczos}). The procedure is an orthogonal similarity, and with full re-orthogonalisation it is backward stable~\cite{Parlett1998,GraggHarrod1984}. In double precision we obtain $\max_k|\lambda_k(J_n)-\gamma_k|/\gamma_n\le1.6\times10^{-15}$ for $n\in\{100,400,1600\}$, with $\|Q^\top Q-I\|_{\max}\le7.6\times10^{-15}$. In 60-digit arithmetic~\cite{mpmath}, the eigenvalues of $J_{10}$ reproduce the first ten zeros to $1.5\times10^{-59}$. Table~\ref{tab:J10} lists $J_{10}$.

\begin{algorithm}[!htbp]
\caption{Riemann walk Hamiltonian from the zeros (Lanczos with re-orthogonalisation)}\label{alg:lanczos}
\begin{algorithmic}[1]
\Require ordinates $\gamma_1<\cdots<\gamma_n$
\State $q_1\gets n^{-1/2}(1,\ldots,1)^\top$,\quad $q_0\gets0$,\quad $b_0\gets0$
\For{$j=1,\ldots,n$}
  \State $v\gets\Gamma_nq_j-b_{j-1}q_{j-1}$;\quad $a_j\gets q_j^\top v$;\quad $v\gets v-a_jq_j$
  \State $v\gets v-Q_j(Q_j^\top v)$ \textbf{twice}\Comment{$Q_j=[q_1,\ldots,q_j]$}
  \If{$j<n$} $b_j\gets\|v\|_2$;\quad $q_{j+1}\gets v/b_j$ \EndIf
\EndFor
\State \Return $J_n=\operatorname{tridiag}(b,a,b)$ and $V_n=Q^\top$ (rows of $Q$ are eigenvectors)
\end{algorithmic}
\end{algorithm}

\begin{table}[!htbp]
\caption{Riemann walk Hamiltonian $J_{10}$ (first 16 significant digits of a 60-digit computation). Its spectrum is $\{\gamma_1,\ldots,\gamma_{10}\}=\{14.1347\ldots,\ldots,49.7738\ldots\}$; $\sum_ja_j=\sum_k\gamma_k$ holds to all 60 digits.}\label{tab:J10}
\centering\small
\begin{tabular}{@{}rrr@{}}
\toprule
$j$ & $a_j$ & $b_j$\\
\midrule
1 & 34.31385138849783 & 11.17798525743607\\
2 & 31.02062773421768 & 10.43129189174197\\
3 & 31.17839200186862 & 9.578785102411620\\
4 & 31.76273007973806 & 8.263392777872983\\
5 & 32.81221645422097 & 7.008435950291461\\
6 & 36.22701129811827 & 8.414550444038723\\
7 & 35.01174491231259 & 7.047914469321004\\
8 & 37.15652937161097 & 4.093334192788387\\
9 & 36.09184936150360 & 4.110318211919875\\
10 & 37.56356128288967 & --\\
\bottomrule
\end{tabular}
\end{table}

\section{Growth of the encoded subset}\label{sec:growth}

We now let $n\to\infty$ and ask how the chain responds to the growth of the subset $\{\gamma_k\}_{k\le n}$. We write
\begin{equation}\label{eq:tau}
\tau_n:=\log\frac{\gamma_n}{2\pi e},\qquad \tH(n):=\frac{2\pi n}{\gamma_n}.
\end{equation}
The quantity $\tH$ is $2\pi$ times the mean level density $n/\gamma_n$ of $J_n$ on $[0,\gamma_n]$, i.e.\ the Heisenberg time of the walk. Note that $\tau_n>0$ for $n\ge2$.

\begin{lemma}
\label{lem:moments}
For every integer $m\ge0$, as $T\to\infty$,
\begin{equation}\label{eq:Sm}
S_m(T):=\sum_{0<\gamma\le T}\gamma^m=\frac{T^{m+1}}{2\pi(m+1)}\Big(\log\frac T{2\pi}-\frac1{m+1}\Big)+O(T^m\log T).
\end{equation}
Moreover 

$$\sum_{\gamma>T}\gamma^{-2}=\dfrac{\log(T/2\pi)+1}{2\pi T}+O\!\Big(\dfrac{\log T}{T^2}\Big).$$
\end{lemma}

\begin{proof}
Write $N=\bar N+E$ with $\bar N(t)=\frac t{2\pi}\log\frac t{2\pi e}$ and $E(t)=O(\log t)$ for $t\ge2$ by the Riemann--von Mangoldt formula. Fix $t_0=2$; $N(t)=0$ on $[0,t_0]$. Stieltjes integration by parts gives 
\[
S_m(T)=\int_{t_0}^Tt^m\,dN(t)=T^mN(T)-m\int_{t_0}^Tt^{m-1}N(t)\,dt.
\]

For the main part, with $L=\log(T/2\pi e)$,
\begin{align*}
T^m\bar N(T)-m\int_{0}^Tt^{m-1}\bar N(t)\,dt&=\frac{T^{m+1}}{2\pi}\Big[L-\frac m{m+1}\Big(L-\frac1{m+1}\Big)\Big]\\
&=\frac{T^{m+1}}{2\pi(m+1)}\Big[L+\frac m{m+1}\Big],
\end{align*}
using 
\[\int_0^Tt^m\log\frac t{c}\,dt=\frac{T^{m+1}}{m+1}(\log\frac Tc-\frac1{m+1}).\]

Since $L+\frac m{m+1}=\log\frac T{2\pi}-\frac1{m+1}$, this is the main term in~\eqref{eq:Sm}. The bounded piece $\int_0^{t_0}$ and the error terms contribute $T^mO(\log T)+m\int_{t_0}^Tt^{m-1}O(\log t)\,dt=O(T^m\log T)$. For the tail, 
\[
\sum_{\gamma>T}\gamma^{-2}=\int_T^\infty t^{-2}dN=-N(T)T^{-2}+2\int_T^\infty N(t)t^{-3}dt
\]

Inserting $\bar N$ gives $\frac1{2\pi T}[-L+2(L+1)]=\frac{L+2}{2\pi T}=\frac{\log(T/2\pi)+1}{2\pi T}$, and $E$ contributes $O(\log T/T^2)$.
\end{proof}

\begin{theorem}
\label{thm:growth}
Let $\mu^{(n)}_m=\frac1n\sum_{k\le n}\gamma_k^m=(J_n^m)_{11}$. For every fixed $m\ge1$,
\begin{equation}\label{eq:mom-asym}
\frac{\mu_m^{(n)}}{\gamma_n^m}=\frac1{m+1}\Big(1+\frac{m}{(m+1)\tau_n}\Big)+O\Big(\frac{\log\gamma_n}{\gamma_n}\Big).
\end{equation}
Consequently:
\begin{enumerate}
\item[(i)] $\dfrac{a_1^{(n)}}{\gamma_n}=\dfrac12+\dfrac1{4\tau_n}+O\Big(\dfrac{\log\gamma_n}{\gamma_n}\Big)$ and $\Big(\dfrac{b_1^{(n)}}{\gamma_n}\Big)^2=\dfrac1{12}-\dfrac1{36\tau_n}-\dfrac1{16\tau_n^2}+O\Big(\dfrac{\log\gamma_n}{\gamma_n}\Big)$.
\item[(ii)] For every fixed $j\ge1$, as $n\to\infty$,
\begin{equation}\label{eq:legendre}
\frac{a_j^{(n)}}{\gamma_n}\longrightarrow\frac12,\qquad \frac{b_j^{(n)}}{\gamma_n}\longrightarrow\frac{j}{2\sqrt{4j^2-1}} ,
\end{equation}
the recurrence coefficients of the shifted Legendre polynomials on $[0,1]$. Equivalently, the rescaled walk $J_n/\gamma_n$ has limiting spectral measure $\mathrm{Unif}[0,1]$ at the root vertex.
\end{enumerate}
\end{theorem}

\begin{proof}
Since $N(\gamma_n)=n$, and $n=\frac{\gamma_n}{2\pi}\tau_n+O(\log\gamma_n)$. Dividing~\eqref{eq:Sm} at $T=\gamma_n$ by $n\gamma_n^m$ gives
\[
\frac{\mu_m^{(n)}}{\gamma_n^m}=\frac{\frac{\gamma_n}{2\pi(m+1)}\big(\tau_n+\frac{m}{m+1}\big)+O(\log\gamma_n)}{\frac{\gamma_n}{2\pi}\tau_n+O(\log\gamma_n)} ,
\]
which is~\eqref{eq:mom-asym}, because $\tau_n$ is bounded below for $n\ge2$. (i) follows from $a_1=\mu_1$ and $b_1^2=\mu_2-\mu_1^2$ (Proposition~\ref{thm:main}(ii) with $p_0=1$): $\frac12(1+\frac1{2\tau})=\frac12+\frac1{4\tau}$, and $\frac13(1+\frac2{3\tau})-\frac14(1+\frac1{2\tau})^2=\frac1{12}-\frac1{36\tau}-\frac1{16\tau^2}$.
(ii) Let $\nu_n$ be the push-forward of $\mu_n$ under $x\mapsto x/\gamma_n$. It is supported in $(0,1]$ and its moments are $\mu^{(n)}_m/\gamma_n^m\to1/(m+1)$, the moments of Lebesgue measure $\lambda$ on $[0,1]$, by~\eqref{eq:mom-asym} and $\tau_n\to\infty$. 

The recurrence coefficients of $\nu_n$ are $a^{(n)}_j/\gamma_n$ and $b^{(n)}_j/\gamma_n$ by scaling. For fixed $j$ and $n>j$, the coefficients $p_0,\ldots,p_j$ of $\nu_n$ are obtained from the Gram matrix
\[G^{(n)}=\left[\int x^{r+s}d\nu_n\right]_{r,s=0}^{j},\]
by a Cholesky factorisation. The Gram matrix converges to the Hilbert matrix $[1/(r+s+1)]$, which is positive definite, and the Cholesky factor depends continuously on a positive definite matrix. Hence the coefficients of $p_0,\ldots,p_j$ converge to those of the orthonormal shifted Legendre polynomials. The quantities $a_{j}=\int xp_{j-1}^2d\nu$ and $b_j=\int xp_{j-1}p_jd\nu$ are polynomials in these coefficients and in the moments, so they converge as well.

For Legendre polynomials on $[-1,1]$ with weight $dx/2$, $a_j=0$ and $b_j=j/\sqrt{4j^2-1}$. The affine map $y=(x+1)/2$ gives $a_j=\frac12$ and $b_j=\frac j{2\sqrt{4j^2-1}}$. Weak convergence $\nu_n\to\lambda$ follows from moment convergence on a compact set.
\end{proof}

\begin{figure}[!htbp]
\centering
\includegraphics[width=\textwidth]{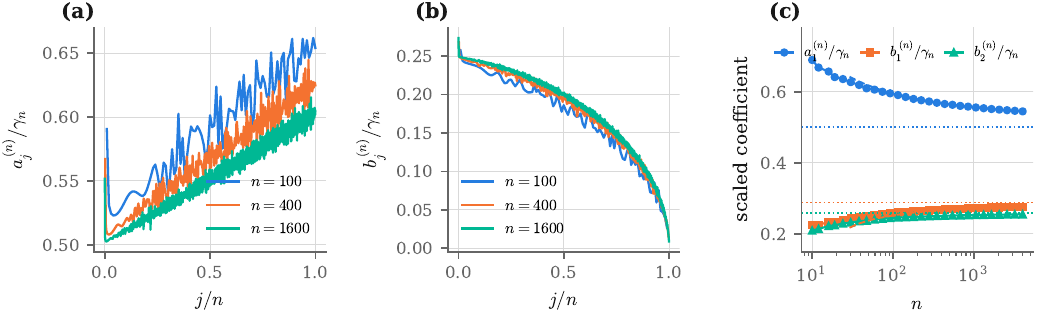}
\caption{Coupling profiles of the Riemann walk. (a) On-site potentials $a_j^{(n)}/\gamma_n$ and (b) hoppings $b_j^{(n)}/\gamma_n$ against $j/n$ for $n=100,400,1600$. The profiles are not nested (Proposition~\ref{prop:nogo}), but they converge in shape; the hopping vanishes at the far end of the chain. (c) Growth of the first couplings with $n$ (markers). Dashed: the refined asymptotics of Theorem~\ref{thm:growth}(i). Dotted: the Legendre limits $\frac12$, $\frac1{2\sqrt3}$, $\frac2{2\sqrt{15}}$ of~\eqref{eq:legendre}. At $n=4000$: $a_1/\gamma_n=0.54477$ (prediction $0.54484$) and $b_1/\gamma_n=0.27641$ (prediction $0.27630$).}
\label{fig:profiles}
\end{figure}

The convergence in~\eqref{eq:legendre} is only logarithmic, at rate $1/\tau_n$, but Theorem~\ref{thm:growth}(i) captures the finite-$n$ values to four digits (Fig.~\ref{fig:profiles}c). The zeros thus behave, from the root of the chain, like a \emph{uniform} spectrum with a $\log$-corrected density. The arithmetic fine structure is invisible to the first couplings and resides in the bulk of the chain, whose profiles in Fig.~\ref{fig:profiles}~(a,b) fluctuate with the zeros.

\begin{proposition}
\label{prop:lambert}
Let $W$ be the principal branch of the Lambert function, $W(y)e^{W(y)}=y$~\cite{Corless1996}. Then, as $n\to\infty$,
\begin{equation}\label{eq:edge}
\|J_n\|=\gamma_n=\frac{2\pi n}{W(n/e)}+O(1),\qquad \tH(n)=\frac{2\pi n}{\gamma_n}=W\!\Big(\frac ne\Big)+O\Big(\frac{\log^2n}{n}\Big).
\end{equation}
\end{proposition}

\begin{proof}
Let $\bar N(T)=\frac T{2\pi}\log\frac T{2\pi e}$. It is increasing for $T>2\pi$, and $\bar N(T^*)=n$ for $T^*=2\pi n/W(n/e)$: with $u=W(n/e)$ we have $T^*/(2\pi e)=e^{u}$, hence $\bar N(T^*)=\frac{T^*}{2\pi}u=n$. 

We have:
\[|\bar N(\gamma_n)-n|=|\bar N(\gamma_n)-N(\gamma_n)|\le C\log\gamma_n.\]

In particular $\bar N(\min(\gamma_n,T^*))\ge n-C\log\gamma_n\ge n/2$ for large $n$, so both $\gamma_n$ and $T^*$ lie in $[\bar N^{-1}(n/2),\bar N^{-1}(2n)]$, where $\log T\asymp\log n$. By the mean value theorem, $|\gamma_n-T^*|\le C\log\gamma_n/\min\bar N'$, and $\bar N'(T)=\frac1{2\pi}\log\frac T{2\pi}\asymp\log n$ on that interval. 

We also have
\[n=\frac{\gamma_n}{2\pi}\tau_n+O(\log\gamma_n),\]
which 
gives $\tH(n)=\tau_n+O(\log\gamma_n/\gamma_n)$. Moreover
\[\tau_n=\log\frac{T^*}{2\pi e}+O(1/T^*)=W(n/e)+O(1/T^*),\] because $\log\frac{T^*}{2\pi e}=\log\frac{n}{e}-\log W(n/e)=W(n/e)$. Finally $\gamma_n\asymp n/\log n$.
\end{proof}

\begin{figure}[!htbp]
\centering
\includegraphics[width=\textwidth]{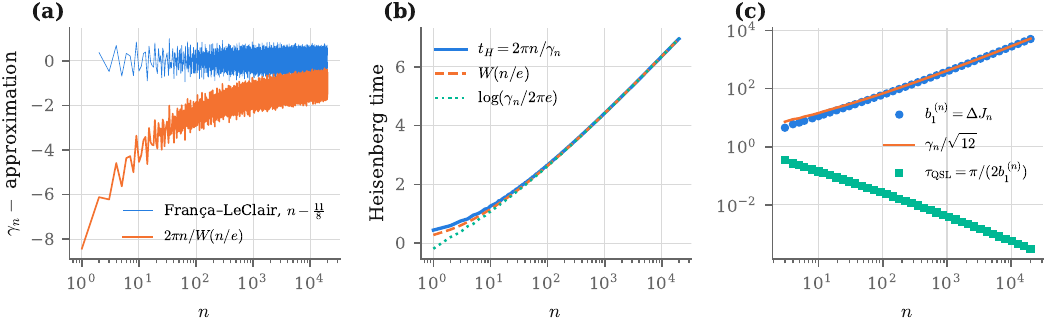}
\caption{Growth laws of the walk. (a) Deviation of the spectral edge $\gamma_n$ from the Lambert-$W$ laws of Proposition~\ref{prop:lambert}. (b) Heisenberg time $\tH=2\pi n/\gamma_n$ against $W(n/e)$ and $\log(\gamma_n/2\pi e)$. (c) Energy spread of the root vertex, $b_1^{(n)}=\Delta J_n$, against $\gamma_n/\sqrt{12}$, and the quantum speed limit $\pi/(2b_1^{(n)})$ of Proposition~\ref{prop:short}.}
\label{fig:growth}
\end{figure}

\begin{remark}
França and LeClair~\cite{FrancaLeClair2015} obtained, from the full asymptotic equation of $N(T)$, the sharper approximation $\gamma_n\approx2\pi(n-\frac{11}8)/W((n-\frac{11}8)/e)$. Over $100\le n\le20\,000$ its deviation from $\gamma_n$ has mean $0.21$ and maximum $0.92$, against a maximum of $3.1$ for $2\pi n/W(n/e)$ (Fig.~\ref{fig:growth}a). In the walk language, the Heisenberg time is \emph{exactly} a Lambert function of the number of encoded zeros, up to $O(\log^2n/n)$. At $n=20\,000$, $\tH=6.96334$ against $W(n/e)=6.96289$, and $\max_{n\ge1000}|\tH(n)-W(n/e)|=7.2\times10^{-3}$ (Fig.~\ref{fig:growth}b).
\end{remark}

\section{Quantum dynamics of the Riemann walk}\label{sec:dynamics}

The walker starts at the root vertex $\ket1$. We write $\psi_j(t)=\bra j U_n(t)\ket1$, the \emph{return amplitude}
\begin{equation}\label{eq:A}
A_n(t)=\psi_1(t)=\frac1n\sum_{k=1}^ne^{-i\gamma_kt},
\end{equation}
and the return probability $P_n(t)=|A_n(t)|^2$.  Equation~\eqref{eq:A} is the reason for the uniform weights: the return amplitude is \emph{the} Fourier transform of the counting measure of the zeros.

\begin{proposition}
\label{prop:short}
\begin{enumerate}
\item[(i)] For $2\le j\le n$, $\psi_j(t)=\dfrac{(-it)^{j-1}}{(j-1)!}\,b_1b_2\cdots b_{j-1}+O(t^{j})$.
\item[(ii)] $P_n(t)=1-(b_1^{(n)})^2t^2+O(t^4)$, where $(b_1^{(n)})^2=\Var_{\mu_n}(\gamma)$ is the energy variance of $\ket1$.
\item[(iii)] $P_n(t)\ge\cos^2(b_1^{(n)}t)$ for $0\le t\le\pi/(2b_1^{(n)})$. Hence the walker cannot leave the root completely before $\tau_\perp\ge\pi/(2b_1^{(n)})=\pi\sqrt3/\gamma_n\,(1+O(1/\tau_n))$.
\end{enumerate}
\end{proposition}

\begin{proof}
(i) $\psi_j(t)=\sum_m\frac{(-it)^m}{m!}(J^m)_{j1}$. By Theorem~\ref{thm:motzkin}~(i), $(J^m)_{j1}=0$ for $m<j-1$, and for $m=j-1$ exactly one Motzkin path exists (all up steps), with weight $b_1\cdots b_{j-1}$.
(ii) $A_n(t)=1-i\mu_1t-\frac12\mu_2t^2+\frac i6\mu_3t^3+O(t^4)$, so $|A_n|^2=1-(\mu_2-\mu_1^2)t^2+O(t^4)$, and $\mu_2-\mu_1^2=(J^2)_{11}-(J)_{11}^2=b_1^2$.
(iii) This is the Mandelstam--Tamm bound in Bhattacharyya form, $\arccos|\braket{\psi(0)}{\psi(t)}|\le\Delta H\,t$~\cite{MandelstamTamm1945,DeffnerCampbell2017}, with $\Delta H=b_1$. The asymptotics follow from Theorem~\ref{thm:growth}~(i).
\end{proof}

\begin{proposition} 
\label{prop:long}
\begin{enumerate}
\item[(i)] For every vertex $j$, 
\[\displaystyle\lim_{T\to\infty}\frac1T\int_0^T|\psi_j(t)|^2dt=\frac1n.\]

More generally, the time-averaged transition matrix $\overline P_{i\to j}=\sum_kV_{ik}^2V_{jk}^2$ is symmetric and doubly stochastic, and its first row is uniform.
\item[(ii)] $\limsup_{t\to\infty}P_n(t)=1$. For every $\varepsilon>0$ there are arbitrarily large $t$ with $P_n(t)>1-\varepsilon$.
\end{enumerate}
\end{proposition}

\begin{proof}
(i) \[|\psi_j|^2=\sum_{k,l}V_{jk}V_{1k}V_{jl}V_{1l}e^{-i(\gamma_k-\gamma_l)t}.\]
Since the $\gamma_k$ are distinct, the time average kills the terms with $k\ne l$ and leaves $\sum_kV_{jk}^2V_{1k}^2=\frac1n\sum_kV_{jk}^2=\frac1n$ by orthogonality.

Symmetry and double stochasticity follow from $\sum_jV_{jk}^2=\sum_kV_{jk}^2=1$.

(ii) Fix $S>0$ and $Q\in\N$. Dirichlet's simultaneous approximation theorem~\cite{HardyWright2008} gives an integer $1\le q\le Q^n$ and integers $p_k$ with
\[|q\,S\gamma_k/2\pi-p_k|\le1/Q\]
for all $k$. With $t=qS\ge S$, $|e^{-i\gamma_kt}-1|\le2\pi/Q$, hence $|A_n(t)-1|\le2\pi/Q$ and $P_n(t)\ge(1-2\pi/Q)^2$.
\end{proof}

\begin{figure}[!htbp]
\centering
\includegraphics[width=\textwidth]{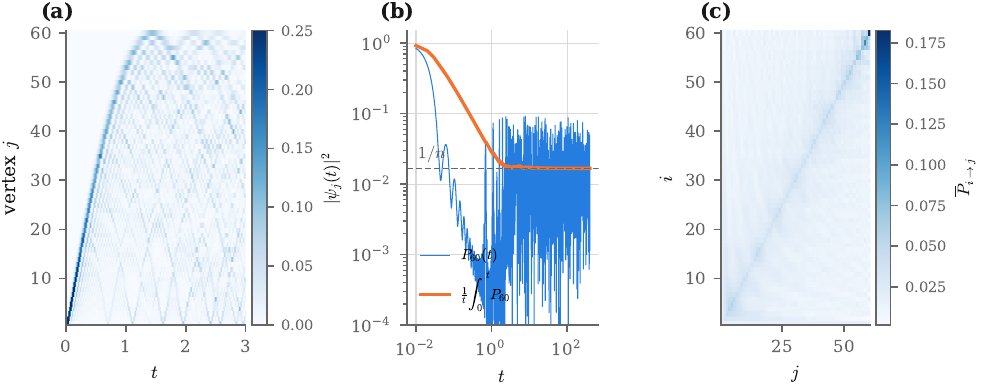}
\caption{Dynamics of the Riemann walk for $n=60$. (a) Occupation probabilities $|\psi_j(t)|^2$ from the root: ballistic front (Proposition~\ref{prop:short}(i)) and reflections at the far end. (b) Return probability $P_{60}(t)$ (logarithmic axes) and its running average, which converges to $1/n$ (Proposition~\ref{prop:long}(i)); at $t=400$ the average is $0.016682$ against $1/60=0.016667$. (c) Time-averaged transition matrix $\overline P_{i\to j}$: its first row is exactly uniform (deviation $1.1\times10^{-16}$).}
\label{fig:dynamics}
\end{figure}

\begin{theorem}
\label{thm:pst}
\begin{enumerate}
\item[(i)] For $n=2$, $J_2=\begin{pmatrix}\bar\gamma&\delta\\\delta&\bar\gamma\end{pmatrix}$ with $\bar\gamma=\frac{\gamma_1+\gamma_2}2$ and $\delta=\frac{\gamma_2-\gamma_1}2$. The walk transfers the walker perfectly, $|\psi_2(\tau)|=1$, at $\tau=\pi/(\gamma_2-\gamma_1)=0.456142\ldots$.
\item[(ii)] Let $n\ge3$. If for some $\tau>0$ and some vertex $j$ (including $j=1$, i.e.\ exact revival) one has $|\bra jU_n(\tau)\ket1|=1$, then $(\gamma_3-\gamma_1)/(\gamma_2-\gamma_1)\in\Q$. In particular, if LI holds, the Riemann walk with $n\ge3$ admits neither perfect state transfer from the root nor exact revivals.
\end{enumerate}
\end{theorem}

\begin{proof}
(i) Taking the Proposition~\ref{thm:main} with $n=2$ gives $a_1=\mu_1=\bar\gamma$ and $b_1^2=\Var=\delta^2$, and $a_2=\gamma_1+\gamma_2-a_1=\bar\gamma$ from the trace. Then 
\[e^{-iJ_2t}\ket1=e^{-i\bar\gamma t}(\cos(\delta t)\ket1-i\sin(\delta t)\ket2),\] 
and $\delta\tau=\pi/2$.

(ii) $|\bra jU\ket1|=1$ means $U(\tau)\ket1=e^{i\phi}\ket j$. Expanding in the eigenbasis gives $V_{1k}e^{-i\gamma_k\tau}=e^{i\phi}V_{jk}$ for all $k$. Since $V_{1k}=n^{-1/2}\neq0$ and $V$ is real, $e^{-i(\gamma_k\tau+\phi)}\in\{\pm1\}$. Squaring gives $e^{-2i\gamma_k\tau}=e^{2i\phi}$ for all $k$, hence $q_k:=(\gamma_k-\gamma_1)\tau/\pi\in\Z$. Here $q_2,q_3\ge1$ because the zeros are distinct. 

Then $q_3(\gamma_2-\gamma_1)=q_2(\gamma_3-\gamma_1)$, i.e.\ $(q_2-q_3)\gamma_1+q_3\gamma_2-q_2\gamma_3=0$, a non-trivial rational relation (since $q_3\ne0$), which contradicts LI.
\end{proof}

\begin{remark}
Theorem~\ref{thm:pst} reformulates LI (restricted to three zeros) as a statement about quantum transport. The irrationality of $(\gamma_3-\gamma_1)/(\gamma_2-\gamma_1)$ is not known, so the theorem cannot be made unconditional. Conversely, an exact-revival protocol in a Riemann walk with $n\ge3$ would be a physical refutation of LI. Proposition~\ref{prop:long}(ii) shows that \emph{approximate} revivals always occur.
\end{remark}

\subsection{The Riemann walk as a Krylov chain: spread complexity}\label{sec:krylov}

Krylov methods describe the dynamics generated by a Hamiltonian $H$ from a seed state $\ket{\psi_0}$ as a single particle hopping on a half-line. The Lanczos recursion applied to $(H,\ket{\psi_0})$ produces an orthonormal Krylov basis $\{\ket{K_m}\}$ in which $H$ is tridiagonal. The \emph{spread complexity} $C(t)=\sum_mm\,|\braket{K_m}{\psi(t)}|^2$ is the mean position of the evolving state on this chain~\cite{ViswanathMuller1994,Parker2019,Balasubramanian2022,Rabinovici2025}. The next proposition shows that the Riemann walk is the Krylov chain of the zeros.

\begin{proposition}
\label{prop:krylov}
Let $H$ be any Hermitian operator on $\C^n$ with simple spectrum $\{\gamma_1,\ldots,\gamma_n\}$ and eigenvectors $\ket{E_k}$, and let $\ket{\psi_0}$ satisfy $|\braket{E_k}{\psi_0}|^2=1/n$ for all $k$ (any uniform superposition of the energy eigenstates). Then:
\begin{enumerate}
\item[(i)] The Lanczos recursion for $(H,\ket{\psi_0})$ runs for exactly $n$ steps, and the matrix of $H$ in the Krylov basis is the Riemann walk Hamiltonian $J_n$. The Lanczos coefficients of the zeros are therefore the couplings $a_j^{(n)},b_j^{(n)}$ of Proposition~\ref{thm:main}, and the Krylov vector $\ket{K_{j-1}}$ corresponds to the vertex $\ket j$.
\item[(ii)] The spread complexity $C_n(t)=\sum_{j=1}^n(j-1)\,|\psi_j(t)|^2$ satisfies $C_n(t)=(b_1^{(n)})^2t^2+O(t^4)$, with $(b_1^{(n)})^2=\Var_{\mu_n}(\gamma)\sim\gamma_n^2/12$.
\item[(iii)] \[\displaystyle\lim_{T\to\infty}\frac1T\int_0^TC_n(t)\,dt=\frac{n-1}2.\]
\item[(iv)] $C_n$ is determined by the survival amplitude $A_n(t)=\frac1n\sum_ke^{-i\gamma_kt}$ alone.
\end{enumerate}
\end{proposition}

\begin{proof}
(i) Write $\ket{\psi_0}=\sum_kc_k\ket{E_k}$ with $|c_k|^2=1/n$. The diagonal unitary $D=\diag(\bar c_k\sqrt n)$ in the eigenbasis commutes with $H$ and maps $\ket{\psi_0}$ to the uniform vector. Hence $(H,\ket{\psi_0})$ is unitarily equivalent to $(\Gamma_n,n^{-1/2}\mathbf 1)$, and the Lanczos recursion, which depends only on inner products, produces the same coefficients for both. For $(\Gamma_n,n^{-1/2}\mathbf 1)$ the Krylov space is all of $\C^n$, because $\dim\mathrm{span}\{\Gamma_n^m\mathbf 1\}_{m<n}=n$ (the Vandermonde matrix of the distinct nodes $\gamma_k$ is invertible). The recursion therefore produces a Jacobi matrix with $b_j>0$, spectrum $\{\gamma_k\}$ and first eigenvector components of modulus $n^{-1/2}$. By Proposition~\ref{thm:main}(iv), it is $J_n$. This is also Algorithm~\ref{alg:lanczos}.
(ii) Write $\psi_2(t)=\sum_m\frac{(-it)^m}{m!}(J^m)_{21}$. The coefficients $(J^m)_{21}$ are real, so odd powers of $t$ are purely imaginary and even powers are real. Hence $|\psi_2(t)|^2=(b_1t)^2+O(t^4)$, since $(J)_{21}=b_1$ and there is no $t^3$ cross term. By Proposition~\ref{prop:short}(i), $|\psi_j(t)|^2=O(t^{2j-2})=O(t^4)$ for $j\ge3$. The asymptotics of $b_1$ are Theorem~\ref{thm:growth}(i).
(iii) By Proposition~\ref{prop:long}(i), each $|\psi_j|^2$ has time average $1/n$, so the average of $C_n$ is $\frac1n\sum_{j=1}^n(j-1)=\frac{n-1}2$.
(iv) The Lanczos coefficients are functions of the moments $\mu_m=(J_n^m)_{11}=i^m\frac{d^m}{dt^m}A_n(t)\big|_{t=0}$ (Theorem~\ref{thm:motzkin}), and $C_n$ is a function of the coefficients.
\end{proof}

Proposition~\ref{prop:krylov} identifies every result of Sections~\ref{sec:construction}--\ref{sec:growth} as a statement about the \emph{Krylov complexity of the Riemann zeros}. Fig.~\ref{fig:profiles} is their Lanczos profile, and Theorem~\ref{thm:growth} says that the first Lanczos coefficients are asymptotically those of a flat (Legendre) spectrum. In the Krylov literature the profile of the coefficients $b_j$ is the main diagnostic of dynamics~\cite{Parker2019,Rabinovici2025}. Here it is computable exactly, from the arithmetic of $\zeta$, for every $n$.

\begin{figure}[!htbp]
\centering
\includegraphics[width=\textwidth]{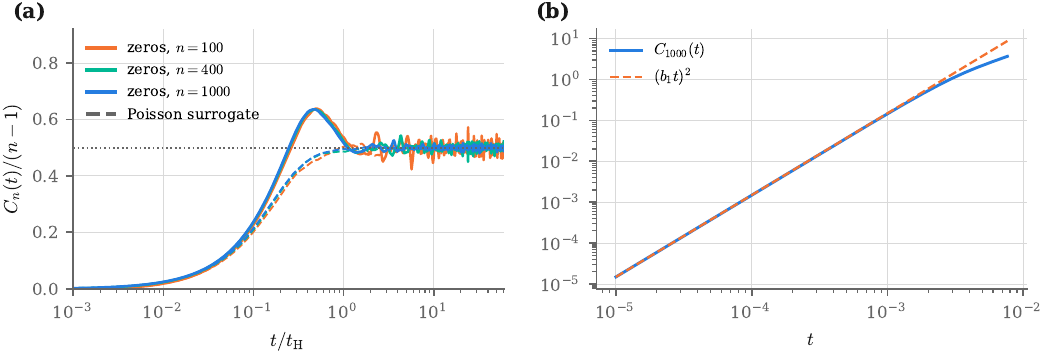}
\caption{Spread (Krylov) complexity of the Riemann walk. (a) $C_n(t)/(n-1)$ against $t/\tH$ for the zeros (solid) and for Poisson surrogates with the same smooth density (dashed, average of six realisations). The dotted line is the exact plateau $\frac12$ of Proposition~\ref{prop:krylov}(iii). The zeros show an $n$-independent peak $\approx0.636$ near $t\approx\frac12\tH$, which is absent for the uncorrelated spectrum. (b) Short-time law $C_n(t)=(b_1t)^2+O(t^4)$ for $n=1000$.}
\label{fig:krylov}
\end{figure}

Fig.~\ref{fig:krylov}(a) shows $C_n(t)/(n-1)$ for $n=100,400,1000$, together with a Poisson surrogate: an uncorrelated spectrum with the same smooth density, obtained by unfolding with the Riemann--Siegel $\vartheta$ function and averaged over six realisations. Both curves relax to the exact plateau $\frac12$ of Proposition~\ref{prop:krylov}(iii); for the zeros, the mean over $t>6\tH$ is $0.4997$ at $n=1000$. Only the zeros overshoot. The spread complexity has a peak of height $0.639$, $0.636$ and $0.636$ (in units of $n-1$) at $t\approx0.49$, $0.48$ and $0.47\,\tH$ for $n=100,400,1000$. The Poisson maxima are $0.53$, $0.51$ and $0.51$, i.e.\ plateau fluctuations. This ``ramp--peak--slope--plateau'' profile is the signature that Balasubramanian, Caputa, Magan and Wu associated with spectral rigidity in chaotic systems~\cite{Balasubramanian2022}. In the Riemann walk it appears with a peak height that is, numerically, independent of $n$, and at a time fixed by the Lambert-$W$ clock $\tH=W(n/e)$ of Proposition~\ref{prop:lambert}. The short-time law of Proposition~\ref{prop:krylov}(ii) holds with a relative deviation below $5\times10^{-4}$ for $t<0.05/b_1$ (Fig.~\ref{fig:krylov}b). We leave as an open problem the derivation of the peak value from the pair-correlation function of the zeros. The natural route is through Theorem~\ref{thm:montgomery}, since $C_n$ and $\overline P_n$ are both quadratic in the amplitudes $\psi_j$.

\section{Arithmetic information carried by the quantum walk}\label{sec:arith}

\subsection{Prime-power resonances}

\begin{theorem}
\label{thm:landau}
Assume RH. For every fixed $x>1$, as $n\to\infty$,
\begin{equation}\label{eq:primes}
A_n(\log x)=-\frac{\Lambda(x)}{\sqrt x\,\tH(n)}+O_x\Big(\frac{\log\gamma_n}{n}\Big),\qquad \tH(n)=\frac{2\pi n}{\gamma_n}=W(n/e)+o(1).
\end{equation}
Consequently:
\begin{enumerate}
\item[(i)] $\lim_{n\to\infty}\tH(n)\,A_n(\log x)=-\Lambda(x)/\sqrt x$. This limit is non-zero if and only if $x$ is a prime power $p^k$, in which case it equals $-\log p/p^{k/2}$.
\item[(ii)] $P_n(\log x)=\dfrac{\Lambda(x)^2}{x\,\tH(n)^2}+O_x\Big(\dfrac{\log\gamma_n}{n\,\tH(n)}\Big)$. At $t=\log p^k$ the return probability exceeds its time average $1/n$ by a factor of order $n/\log^2n$.
\end{enumerate}
\end{theorem}

\begin{proof}
Under RH, $\rho_k=\frac12+i\gamma_k$, so $x^{\rho_k}=\sqrt x\,e^{i\gamma_k\log x}$. The zeros with $0<\gamma\le\gamma_n$ are exactly $\gamma_1,\ldots,\gamma_n$. Taking $T=\gamma_n$ in~\eqref{eq:landau},
\[
\sum_{k=1}^ne^{i\gamma_k\log x}=x^{-1/2}\Big(-\frac{\gamma_n}{2\pi}\Lambda(x)+O_x(\log\gamma_n)\Big).
\]
Complex conjugation and division by $n$ give~\eqref{eq:primes}, because $\Lambda(x)$ is real and $\gamma_n/(2\pi n)=1/\tH(n)$. Proposition~\ref{prop:lambert} supplies $\tH=W(n/e)+o(1)$. 
Item (i) is immediate. For (ii), square~\eqref{eq:primes} and use $\tH\asymp\log n$.
\end{proof}

\begin{figure}[!htbp]
\centering
\includegraphics[width=\textwidth]{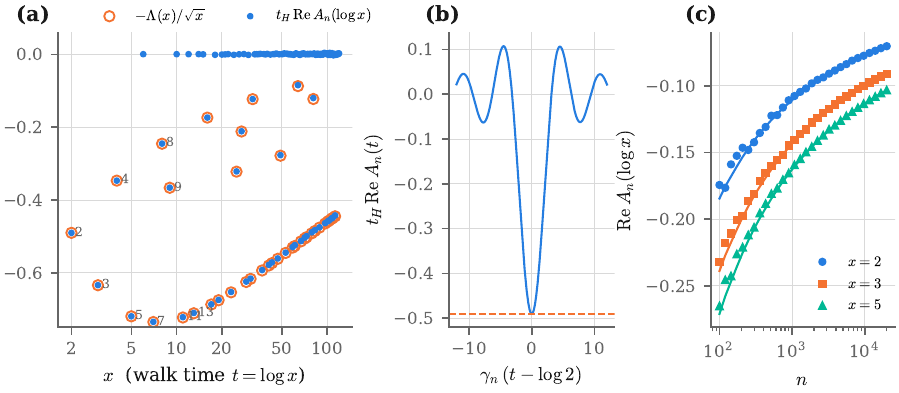}
\caption{Prime-power spectroscopy with the Riemann walk ($n=20\,000$). (a) Rescaled return amplitude $\tH\re A_n(\log x)$ at the integers $2\le x\le120$ (dots) against $-\Lambda(x)/\sqrt x$ (circles). Non-prime-powers sit at zero. (b) Line shape of the resonance at $t=\log2$, on the scale $1/\gamma_n$; the dashed line is $-\log2/\sqrt2$. (c) Convergence of the resonance depths for $x=2,3,5$ as the encoded subset grows (markers), against $-\Lambda(x)/(\sqrt x\,\tH(n))$ (lines).}
\label{fig:primes}
\end{figure}

Theorem~\ref{thm:landau} turns the explicit formula of prime number theory into a quantum measurement. At the walk time $t=\log x$, the return amplitude is real and negative, with depth $\Lambda(x)/(\sqrt x\,\tH)$, exactly when $x$ is a prime power, and it is negligible otherwise. Fig.~\ref{fig:primes} and Table~\ref{tab:primes} show this with $n=20\,000$. For the 79 integers $2\le x\le120$ that are not prime powers, $\max|\tH\re A_n(\log x)|=4.8\times10^{-3}$. For the prime powers, $\max|\tH\re A_n(\log x)+\Lambda(x)/\sqrt x|=3.0\times10^{-3}$. At $x=2$ the imaginary part is $6.7\times10^{-5}$. Each resonance is a line of width $\sim1/\gamma_n$ in $t$ (Fig.~\ref{fig:primes}b), so encoding more zeros sharpens the spectrometer and lets its lines approach $-\Lambda(x)/(\sqrt x\,\tH)$ (Fig.~\ref{fig:primes}c).

The quantity $P_n(t)=|A_n(t)|^2$ coincides with the spectral coherence $C_N(u)$ of~\cite{Ebrahem2026}, read in walk time $u=t$. The two works are complementary, and they differ in four ways.
\begin{enumerate}
\item[(a)] \emph{Physical generator.} In~\cite{Ebrahem2026} the coherence is the survival probability under the abstract diagonal operator $\diag(\gamma_k)$, and the suggested physical picture is a multimode light field. Here the same amplitude is the return amplitude of a \emph{nearest-neighbour} walk, or equivalently of an XX spin chain (Section~\ref{sec:impl}), with explicitly computable couplings. It is measured at a single site, and the chiral walk gives $(\re A_n)^2$ directly (Proposition~\ref{prop:chiral}).
\item[(b)] \emph{Exact normalisation and error term.} Theorem~\ref{thm:landau} gives the amplitude itself, not only its modulus, including the sign. It isolates the scale $\tH(n)=2\pi n/\gamma_n=W(n/e)+O(\log^2n/n)$, with the error $O_x(\log\gamma_n/n)$ inherited from the Landau--Gonek formula~\cite{Gonek1993}. This is what makes the four-digit agreement of Table~\ref{tab:primes} a prediction rather than a fit.
\item[(c)] \emph{Embedding in the dynamics.} Here the echoes are one feature of a complete dynamical picture: they sit on the ramp of the smoothed return probability, whose envelope is Montgomery's form factor (Theorem~\ref{thm:montgomery}), and they coexist with the spread-complexity peak of Section~\ref{sec:krylov}.
\item[(d)] \emph{Statistical detection laws.} Conversely,~\cite{Ebrahem2026} quantifies how well prime powers can be separated from other integers at finite height. It gives receiver-operating-characteristic (ROC) curves and a readable range $X/\log X\approx0.97\,T/2\pi$, shows that the readout fails for Poisson and GUE surrogates, and finds a Debye--Waller attenuation $e^{-\delta^2\log^2n/2}$ under errors $\delta$ in the ordinates. These results apply verbatim to the Riemann walk. In particular, the Debye--Waller factor bounds the tolerable calibration error of the on-site energies in an implementation.
\end{enumerate}

\begin{table}[!htbp]
\caption{Prime-power resonances of the Riemann walk with $n=20\,000$ ($\gamma_n=18046.4643$, $\tH=6.963342$): measured return amplitude against the prediction of Theorem~\ref{thm:landau}.}\label{tab:primes}
\centering\small
\begin{tabular}{@{}rrrr@{}}
\toprule
$x$ & $\Lambda(x)$ & $\re A_n(\log x)$ & $-\Lambda(x)/(\sqrt x\,\tH)$\\
\midrule
2 & $\log 2$ & $-0.070410$ & $-0.070387$\\
3 & $\log 3$ & $-0.091048$ & $-0.091089$\\
4 & $\log 2$ & $-0.049778$ & $-0.049771$\\
5 & $\log 5$ & $-0.103354$ & $-0.103365$\\
7 & $\log 7$ & $-0.105547$ & $-0.105622$\\
8 & $\log 2$ & $-0.035142$ & $-0.035194$\\
9 & $\log 3$ & $-0.052565$ & $-0.052590$\\
11 & $\log 11$ & $-0.103711$ & $-0.103828$\\
\bottomrule
\end{tabular}
\end{table}

\subsection{Montgomery's form factor as a smoothed return probability}

\begin{theorem}
\label{thm:montgomery}
Define $\overline P_n(t)=\int_{\R}e^{-2|s|}P_n(t+s)\,ds$. Then:
\begin{enumerate}
\item[(i)] $\displaystyle\overline P_n(t)=\frac1{n^2}\sum_{j,k=1}^nw(\gamma_j-\gamma_k)\cos\big((\gamma_j-\gamma_k)t\big)$ with $w(u)=\frac4{4+u^2}$.
\item[(ii)] $\displaystyle n\,\overline P_n(\alpha\log\gamma_n)=\kappa_n\,F(\alpha;\gamma_n)$, where $\kappa_n=\frac{\gamma_n\log\gamma_n}{2\pi n}\to1$.
\item[(iii)] Assuming RH, uniformly for $0\le\alpha\le1$,
\[
n\,\overline P_n(\alpha\log\gamma_n)=\kappa_n\Big[(1+o(1))\gamma_n^{-2\alpha}\log\gamma_n+\alpha+o(1)\Big].
\]
In particular, for $t=\alpha\log\gamma_n$ with $\alpha$ bounded away from $0$ and $1$, $n\overline P_n(t)=t/\tH(n)+o(1)$: the smoothed return probability grows linearly, with slope $1/\tH$.
\item[(iv)] $\lim_{T\to\infty}\frac1T\int_0^T\overline P_n(t)\,dt=\frac1n$, unconditionally.
\end{enumerate}
\end{theorem}

\begin{proof}
(i) 
\[P_n(t+s)=n^{-2}\sum_{j,k}e^{-i(\gamma_j-\gamma_k)(t+s)}\]
and
\[\int_\R e^{-2|s|}e^{-ius}ds=4/(4+u^2).\]

The sum is real because it is symmetric in $(j,k)$.
(ii) Put $t=\alpha\log\gamma_n$ in (i) and compare with~\eqref{eq:montF} at $T=\gamma_n$, where the summation set is $\{\gamma_1,\ldots,\gamma_n\}$. Since: $T^{i\alpha(\gamma-\gamma')}=e^{i(\gamma-\gamma')t}$, $\kappa_n\to1$ by the Riemann–von Mangoldt formula. (iii) Combine (ii) with Montgomery's theorem and use
\[\kappa_n\alpha=\kappa_nt/\log\gamma_n=\gamma_nt/(2\pi n)=t/\tH.\]
(iv) The off-diagonal terms in (i) average to zero, and the diagonal gives $n\cdot w(0)/n^2=1/n$.
\end{proof}

Montgomery's function therefore has a direct dynamical meaning: up to $\kappa_n\to1$, it is the return probability of the Riemann walk averaged against the Laplace kernel $e^{-2|s|}$. Combining Theorem~\ref{thm:montgomery} with the GUE conjecture applied at each height 
gives a parameter-free finite-$n$ prediction for the whole curve.

\begin{conjecture}
\label{conj:gue}
For $t>0$,
\begin{equation}\label{eq:gue}
n\,\overline P_n(t)\approx e^{-2t}\Big(\tH+\frac1{\tH}\Big)+\frac1n\sum_{k=1}^n\min\Big(\frac{t}{\log(\gamma_k/2\pi)},1\Big).
\end{equation}
The first term is the smooth (uncorrelated) part, $e^{-2t}\frac{2\pi}n\int\bar\rho^{\,2}$ with $\bar\rho(u)=\frac1{2\pi}\log\frac u{2\pi}$. The second is the self-term minus the GUE correlation hole: the Fourier transform of $1-(\sin\pi\bar\rho r/\pi\bar\rho r)^2$ is a triangle that closes at the local Heisenberg time $\log(\gamma_k/2\pi)$.
\end{conjecture}

\begin{figure}[!htbp]
\centering
\includegraphics[width=\textwidth]{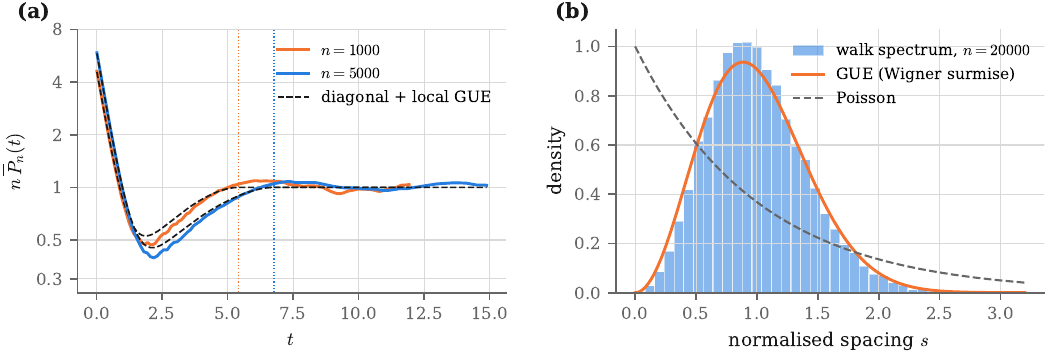}
\caption{(a) Smoothed return probability $n\overline P_n(t)$ for $n=1000$ and $5000$ (exact $O(n^2)$ evaluation of Theorem~\ref{thm:montgomery}(i)), showing the decay, the GUE correlation hole, the linear ramp and the plateau at $1$. Dashed: the parameter-free prediction~\eqref{eq:gue}. Dotted verticals: $\log(\gamma_n/2\pi)$. (b) Nearest-neighbour spacings of the walk spectrum ($n=20\,000$, unfolded with the Riemann--Siegel $\vartheta$ function) against the GUE Wigner surmise and the Poisson law.}
\label{fig:ff}
\end{figure}

Fig.~\ref{fig:ff}(a) compares~\eqref{eq:gue} with the exact $n\overline P_n$. The mean relative deviation for $t>0.5$ is $4.4\%$ for $n=1000$ and $3.7\%$ for $n=5000$. At $t=0.01$ the values are $4.61$ against $4.56$ and $5.87$ against $5.82$. For large $t$ the plateaus are $0.989$ and $1.011$. The largest residual sits in the correlation hole ($t\approx2$--$3$), where~\eqref{eq:gue} overestimates by about $10\%$. Arithmetic corrections to the GUE form factor of the zeros, of Bogomolny--Keating type~\cite{BogomolnyKeating1996}, are a natural candidate for this residual; we do not attempt to quantify them here. The level repulsion behind the hole is visible in the spacing statistics (Fig.~\ref{fig:ff}b; minimum normalised spacing $0.042$, variance $0.157$ against $0.178$ for the Wigner surmise). The smaller variance is the known slow, height-dependent approach of the zeros to the GUE limit~\cite{Odlyzko1987}.

In the language of quantum chaos~\cite{Berry1985,BGS1984}, the Riemann quantum walk is a \emph{physical} Hamiltonian, local and real, whose survival probability shows the full ``slope--dip--ramp--plateau'' sequence of a chaotic system with GUE statistics. Its Heisenberg time is the explicit Lambert function of Proposition~\ref{prop:lambert}, and at the times $\log p^k$ its return amplitude carries the explicit-formula resonances of Theorem~\ref{thm:landau}.

\section{The chiral Riemann walk and the $\Xi$ function}\label{sec:chiral}

Apply Proposition~\ref{thm:main} to the symmetric measure $\mu_n^\pm=\frac1{2n}\sum_{k\le n}(\delta_{\gamma_k}+\delta_{-\gamma_k})$ to obtain a $2n\times2n$ Jacobi matrix $K_{2n}$, the \emph{chiral Riemann walk}, with spectrum $\{\pm\gamma_k\}_{k\le n}$.

\begin{proposition}
\label{prop:chiral}
$K_{2n}$ has zero diagonal: it is a walk on a bipartite path with no on-site potential. With $R=\diag((-1)^{j})$, it satisfies $RK_{2n}R=-K_{2n}$. Its return amplitude is real and equals the real part of the Riemann walk amplitude:
\begin{equation}\label{eq:chiralA}
\bra1e^{-iK_{2n}t}\ket1=\frac1n\sum_{k=1}^n\cos(\gamma_kt)=\re A_n(t).
\end{equation}
\end{proposition}

\begin{proof}
The polynomials $\tilde p_j(x)=(-1)^jp_j(-x)$ are orthonormal for the reflected measure, which is $\mu_n^\pm$ itself, and they have positive leading coefficients. By uniqueness in Proposition~\ref{thm:main}(i), $\tilde p_j=p_j$, so each $p_j^2$ is even and $a_{j+1}=\int xp_j^2\,d\mu^\pm_n=0$. Anticommutation with $R$ holds for every tridiagonal matrix with zero diagonal. Formula~\eqref{eq:chiralA} follows from~\eqref{eq:U} with weights $1/(2n)$.
\end{proof}

\begin{theorem}
\label{thm:xi}
Assume RH. Then $K_{2n}$ is invertible and
\begin{equation}\label{eq:det}
D_n(z):=\det\big(I-zK_{2n}^{-1}\big)=\prod_{k=1}^n\Big(1-\frac{z^2}{\gamma_k^2}\Big)\xrightarrow[n\to\infty]{}\frac{\Xi(z)}{\Xi(0)},
\end{equation}
where:
\[
\Xi(t)=\frac{1}{2}\left(\frac{1}{2}+it\right)\left(it-\frac{1}{2}\right)\pi^{\frac{-\left(\frac{1}{2}+it\right)}{2}}\Gamma\left(\frac{1}{4}+\frac{it}{2}\right)\zeta\left(\frac{1}{2}+it\right),
\]
uniformly on compact subsets of $\C$. Quantitatively, for $|z|\le\gamma_n/2$,
\begin{equation}\label{eq:xi-err}
\Big|\log\frac{\Xi(z)}{\Xi(0)D_n(z)}\Big|\le\frac43|z|^2\Big[\frac{\log(\gamma_n/2\pi)+1}{2\pi\gamma_n}+O\Big(\frac{\log\gamma_n}{\gamma_n^2}\Big)\Big].
\end{equation}
Moreover:
\begin{enumerate}
\item[(i)] $\Tr K_{2n}^{-2}=2\sum_{k\le n}\gamma_k^{-2}\to-\Xi''(0)/\Xi(0)$.
\item[(ii)] For $E\in\C\setminus\{\pm\gamma_k\}_{k\ge1}$, the root Green function satisfies
\[n\,\bra1(E-K_{2n})^{-1}\ket1\longrightarrow\frac{\Xi'(E)}{2\,\Xi(E)}.\]
\end{enumerate}
\end{theorem}

\begin{proof}
The eigenvalues of $K_{2n}^{-1}$ are $\pm1/\gamma_k$, which gives the product. $\Xi$ is even and entire of order one, so $G(u)=\Xi(\sqrt u)$ is entire of order $\frac12$. Under RH its zeros are $u=\gamma_k^2$, and $\sum\gamma_k^{-2}<\infty$ by Lemma~\ref{lem:moments}. Hadamard's theorem (genus $0$)~\cite{Levin1996} gives $G(u)=G(0)\prod_k(1-u/\gamma_k^2)$, i.e.\ $\Xi(z)/\Xi(0)=\prod_{k\ge1}(1-z^2/\gamma_k^2)$, with locally uniform convergence. Hence $\Xi(z)/(\Xi(0)D_n(z))=\prod_{k>n}(1-u_k)$ with $u_k=z^2/\gamma_k^2$ and $|u_k|\le\frac14$. For $|u|\le\frac14$, $|\log(1-u)|\le|u|/(1-|u|)\le\frac43|u|$, so the left side of~\eqref{eq:xi-err} is at most $\frac43|z|^2\sum_{k>n}\gamma_k^{-2}$, and Lemma~\ref{lem:moments} applies. (i) Compare the coefficients of $z^2$ in $\log D_n(z)=-\sum_k\sum_{m\ge1}z^{2m}/(m\gamma_k^{2m})$; the convergence follows from~\eqref{eq:xi-err}. (ii) By~\eqref{eq:U}, $n\bra1(E-K)^{-1}\ket1=\frac12\sum_k\big(\frac1{E-\gamma_k}+\frac1{E+\gamma_k}\big)=\frac12\frac{D_n'(E)}{D_n(E)}$. Locally uniform convergence of analytic functions carries over to their logarithmic derivatives away from the zeros.
\end{proof}

\begin{figure}[!htbp]
\centering
\includegraphics[width=\textwidth]{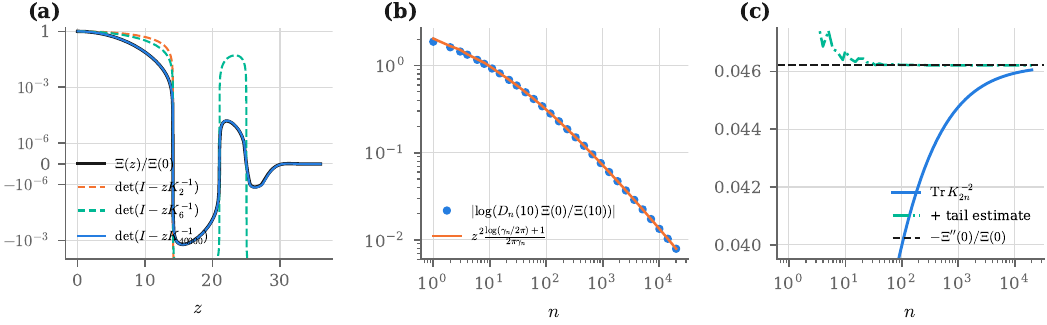}
\caption{The chiral Riemann walk and $\Xi$. (a) $\Xi(z)/\Xi(0)$ against the walk determinants $D_n(z)=\det(I-zK_{2n}^{-1})$ for $n=1,3$ and $20\,000$ (symmetric-log axis). (b) Error at $z=10$ against $n$, compared with the tail term of~\eqref{eq:xi-err} without the factor $\frac43$; the two agree to four digits ($7.9043\times10^{-3}$ against $7.9045\times10^{-3}$ at $n=20\,000$). (c) $\Tr K_{2n}^{-2}$ and its tail-corrected value against $-\Xi''(0)/\Xi(0)=0.0462099862\ldots$}
\label{fig:xi}
\end{figure}


\section{Implementation and complexity}\label{sec:impl}

In the single-excitation sector, the XX chain
\[
H_{\rm XX}=\sum_{j=1}^{n-1}\frac{b_j}{2}\big(X_jX_{j+1}+Y_jY_{j+1}\big)+\sum_{j=1}^n\frac{a_j}{2}(I-Z_j)
\]
acts on $\mathrm{span}\{\ket{0\cdots1_j\cdots0}\}$ exactly as $J_n$~\cite{Christandl2004,VinetZhedanov2012}. The Riemann quantum
walk is therefore an engineered spin chain whose couplings are those of Table~\ref{tab:J10} or Fig.~\ref{fig:profiles}, up to a global rescaling $J_n\mapsto J_n/\gamma_n$ that maps the band into $(0,1]$ and stretches time by $\gamma_n$. Arrays of evanescently coupled waveguides realise the same Hamiltonian, with propagation distance playing the role of time~\cite{Perets2008}. The dynamic range of the hoppings is moderate: $0<b_j/\gamma_n\le0.28$, and the hoppings decay smoothly towards the far end (Fig.~\ref{fig:profiles}b).


With $\lceil\log_2n\rceil$ qubits, $J_n=D+B_{\rm even}+B_{\rm odd}$ is a sum of three $1$-sparse Hermitian matrices, so $e^{-iJ_nt}$ admits standard product-formula or Taylor-series simulation~\cite{BerryChildsCleveKothariSomma2015}. The quantity of Theorem~\ref{thm:landau} is $\re\bra1U_n(\log x)\ket1$, which a Hadamard test estimates with an ancilla. Resolving a resonance of depth $\Lambda(x)/(\sqrt x\,\tH)$ requires $M\gtrsim x\,\tH^2/\Lambda(x)^2$ shots. Alternatively, the chiral walk~\eqref{eq:chiralA} gives $(\re A_n)^2$ directly as a return probability, without an ancilla.


Building $J_n$ requires knowing $\gamma_1,\ldots,\gamma_n$, and the dynamics of an $n$-level system can be simulated classically in time polynomial in $n$. We therefore make \emph{no} claim of a computational speed-up for number-theoretic tasks. The contribution is structural. The arithmetic of $\zeta$ (primes through Landau, pair correlation through Montgomery, $\Xi$ through Hadamard) is mapped onto quantum observables of a local, physically realisable Hamiltonian with a closed-form combinatorial description. This turns the walk into an analog testbed in which these number-theoretic laws can be checked by measuring transport.

\section{Discussion and conclusions}\label{sec:concl}

We constructed the Riemann quantum walk, a continuous-time quantum walk on a weighted path whose Hamiltonian is the unique Jacobi matrix with spectrum $\{\gamma_1,\ldots,\gamma_n\}$ and uniform root weights. The diagonal factor of its evolution operator is \emph{exactly} $e^{-it\diag(\gamma_1,\ldots,\gamma_n)}$. The construction is combinatorial: the couplings are the recurrence coefficients of the orthogonal polynomials of the zeros, and the power sums of the zeros are weighted Motzkin paths. Compared with the Riemannian quantum circuit of Ramos and Mendes~\cite{RamosMendes2014}, the encoding is linear rather than Cayley-compressed, it works for every $n$, and it is local. Compared with Konno's quantum-walk/zeta correspondences~\cite{KonnoSato2012,KomatsuKonnoSato2021}, it runs in the opposite direction: from $\zeta$ to a graph.

The walk exposes several properties of the zeros and of $\zeta$, either new or recast in a new form.
\begin{itemize}
\item \emph{Riemann--Jacobi coefficients.} The sequences $a_j^{(n)},b_j^{(n)}$ are new invariants of finite sets of zeros. Their root asymptotics are universal (shifted Legendre, with explicit $1/\tau_n$ corrections), while their bulk profiles carry arithmetic fluctuations (Theorem~\ref{thm:growth}, Fig.~\ref{fig:profiles}).
\item \emph{Rigidity under growth.} No chain realises the zeros in a nested way (Proposition~\ref{prop:nogo}). Adding one zero re-wires the whole chain.
\item \emph{Lambert-$W$ clock.} The Heisenberg time of the walk is $W(n/e)$ up to $O(\log^2 n/n)$, and the spectral edge is $2\pi n/W(n/e)+O(1)$ (Proposition~\ref{prop:lambert}).
\item \emph{Prime-power spectroscopy.} Under RH, $\tH A_n(\log x)\to-\Lambda(x)/\sqrt x$ (Theorem~\ref{thm:landau}), observed with four-digit accuracy at $n=20\,000$.
\item \emph{Pair correlation as transport.} Montgomery's $F(\alpha)$ is a smoothed survival probability (Theorem~\ref{thm:montgomery}), and a parameter-free diagonal-plus-local-GUE formula describes it to about $4\%$.
\item \emph{$\Xi$ as a determinant.} Under RH, $\det(I-zK_{2n}^{-1})\to\Xi(z)/\Xi(0)$ with an explicit error, and the Green function of the chiral walk converges to $\Xi'/(2\Xi)$ (Theorem~\ref{thm:xi}).
\item \emph{Krylov complexity of the zeros.} The walk is the Krylov chain of the zeros (Proposition~\ref{prop:krylov}). Its spread complexity has an exact plateau at $(n-1)/2$ and a rigidity-induced peak at $\approx0.64(n-1)$ that a Poisson spectrum does not have.
\item \emph{Transport versus LI.} Perfect state transfer or exact revival for $n\ge3$ is incompatible with the linear independence of the zeros (Theorem~\ref{thm:pst}).
\end{itemize}

Several directions remain open. One is an analytic derivation of the spread-complexity peak of Fig.~\ref{fig:krylov} from the pair correlation of the zeros. Another is the bulk asymptotics of $a^{(n)}_j,b^{(n)}_j$ for $j/n$ fixed, an equilibrium problem for the counting measure of the zeros. A third is the analogous walks for Dirichlet $L$-functions, where Theorem~\ref{thm:landau} would resolve primes in arithmetic progressions and connect with Chebyshev's bias~\cite{RubinsteinSarnak1994}. A fourth is the entanglement of the walk state in the spin-chain picture, in the spirit of the Riemannian states of~\cite{RamosMendes2014}. Finally, Konno-type weak limit theorems~\cite{Konno2002QIP,Konno2005PRE} for the position distribution $|\psi_j(t)|^2$ as $n,t\to\infty$ remain to be established.

\section*{Acknowledgments}
This work was funded by a cooperation agreement between the Federal University
of Minas Gerais and Banco Inter through the project \textit{Quantum Paradigms and Potential Applications to the Financial Market}. 


\section*{Conflict of interest}
D.L.F. is employed by Banco Inter, which partially funded this work; the funder had no role in the study design or interpretation.


\section*{Declaration of generative AI use}

The authors used Claude Opus 5.5 (Anthropic) to assist in developing the constructions and proofs, writing the numerical code, producing the figures, and drafting the manuscript. The authors checked all results, proofs and numerical values and take full responsibility for the content.

\appendix

\section{Numerical methods}\label{app:numerics}

\paragraph{Zeros.} The first $600$ ordinates were computed with \texttt{mpmath.zetazero} at 30 digits~\cite{mpmath}. The remaining ones, up to $n=20\,000$ ($\gamma_{20000}=18046.4642962392\ldots$), were computed from the Riemann--Siegel formula with the corrections $C_0,C_1,C_2$ of Gabcke~\cite{Gabcke1979}, tabulated by Chebyshev interpolation from 40-digit derivatives of $\Psi(p)=\cos 2\pi(p^2-p-\frac1{16})/\cos2\pi p$. Sign changes of $Z(t)$ were located on a grid of about $12\cdot2\pi$ points per mean spacing and refined by Brent's method. In every block of length $400$, the count of zeros was checked against \texttt{mpmath.nzeros}, which is equivalent to Turing's method. Twelve random indices were checked against \texttt{mpmath.zetazero}, with maximum deviation $1.8\times10^{-9}$.

\paragraph{Walk matrices.} $J_n$ was built with Algorithm~\ref{alg:lanczos} in double precision, and with the Stieltjes procedure in 60-digit arithmetic for $n=10$. The form factor of Fig.~\ref{fig:ff}(a) is the exact double sum of Theorem~\ref{thm:montgomery}(i), evaluated in $O(n^2)$ operations per time. Return amplitudes were evaluated directly from~\eqref{eq:A}; for $n\le1600$, the spectral decomposition of $J_n$ reproduces them to machine precision.

\bibliographystyle{unsrtnat}
\bibliography{references}

\end{document}